\pdfoutput=1
\documentclass[letterpaper]{article} 
\usepackage{aaai2027}
\nocopyright
\usepackage[hyphens]{url}  
\usepackage{graphicx} 
\usepackage{natbib}  
\usepackage{caption} 
\usepackage{amsmath}
\usepackage{amssymb}
\usepackage{algorithm}
\usepackage{algpseudocode}

\usepackage{booktabs}
\usepackage{multirow}
\usepackage{tabularx}
\usepackage{array}
\usepackage{colortbl}
\definecolor{TableGroupGray}{rgb}{0.910,0.910,0.910}
\definecolor{TableHighlightBlue}{rgb}{0.882,0.945,0.984}

\newcolumntype{Y}{>{\centering\arraybackslash}X}
\newcolumntype{L}[1]{>{\raggedright\arraybackslash}p{#1}}
\newcolumntype{C}[1]{>{\centering\arraybackslash}p{#1}}

\newcommand{\firstgrouprow}[2]{%
    \rowcolor{TableGroupGray}%
    \multicolumn{#1}{c}{\textbf{#2}} \\
    \midrule
}
\newcommand{\grouprow}[2]{%
    \midrule
    \rowcolor{TableGroupGray}%
    \multicolumn{#1}{c}{\textbf{#2}} \\
    \midrule
}

\newcommand{\bestmetricdelta}[2]{\textbf{#1}\,\textbf{(#2)}}

\title{CoTAC: Codec-Prior-Guided Token Triage and Compression for\\Streaming Video Understanding}

\author{
    Yinghao Zeng,
    Qianyu Wang,
    Yuanchao Bai\corresponding,
    Junjun Jiang,
    Xianming Liu
}
\affiliations{
    Harbin Institute of Technology
}

\begin{document}

\maketitle
\begingroup
\renewcommand\thefootnote{}%
\footnotetext{Code is available at \url{https://github.com/Yinghao-Pro/CoTAC}.}%
\endgroup

\begin{abstract}
Multimodal large language models (MLLMs) have made substantial progress in video understanding. However, continuously accumulated visual tokens in streaming
inputs create growing computation and memory costs. Most existing streaming methods typically select or compress tokens only after visual encoding or prefill, leaving substantial frontend overhead during online inference. Recent studies have explored codec priors, which naturally encode the spatiotemporal redundancy of videos, but these methods often require costly training and are rarely designed for causal streaming scenarios. To address these limitations, we propose \textbf{CoTAC} (Codec-Prior-Guided Token Triage and Compression for Streaming Video Understanding), a strictly causal, training-free, and plug-and-play framework that uses codec priors to guide sampling, token triage, and KV cache compression. Specifically, CoTAC adaptively samples frames according to their coding costs: all I-frames are retained as scene anchors, whereas P-frames are sampled densely in rapidly changing segments and sparsely in static segments. It then uses macroblock-level motion vectors to classify visual tokens into dynamic, static details, and background. Finally, CoTAC applies type-aware KV cache compression to remove
spatiotemporal redundancy from both static and dynamic memories. This design maintains bounded memory usage for video streams of arbitrary length. Under the same 6K KV cache budget, CoTAC reduces peak GPU memory by up to \(8.3\%\) and time to first token (TTFT) by up to \(26.4\%\) compared with the most efficient competing method in our evaluation. It further achieves a steady-state real-time factor of \(0.429\) and strong accuracy among training-free methods, reaching \(81.96\%\) on StreamingBench and \(62.32\%\) on OVO-Bench.
\end{abstract}

\begin{figure}[t]
    \centering
    \includegraphics[width=\columnwidth]{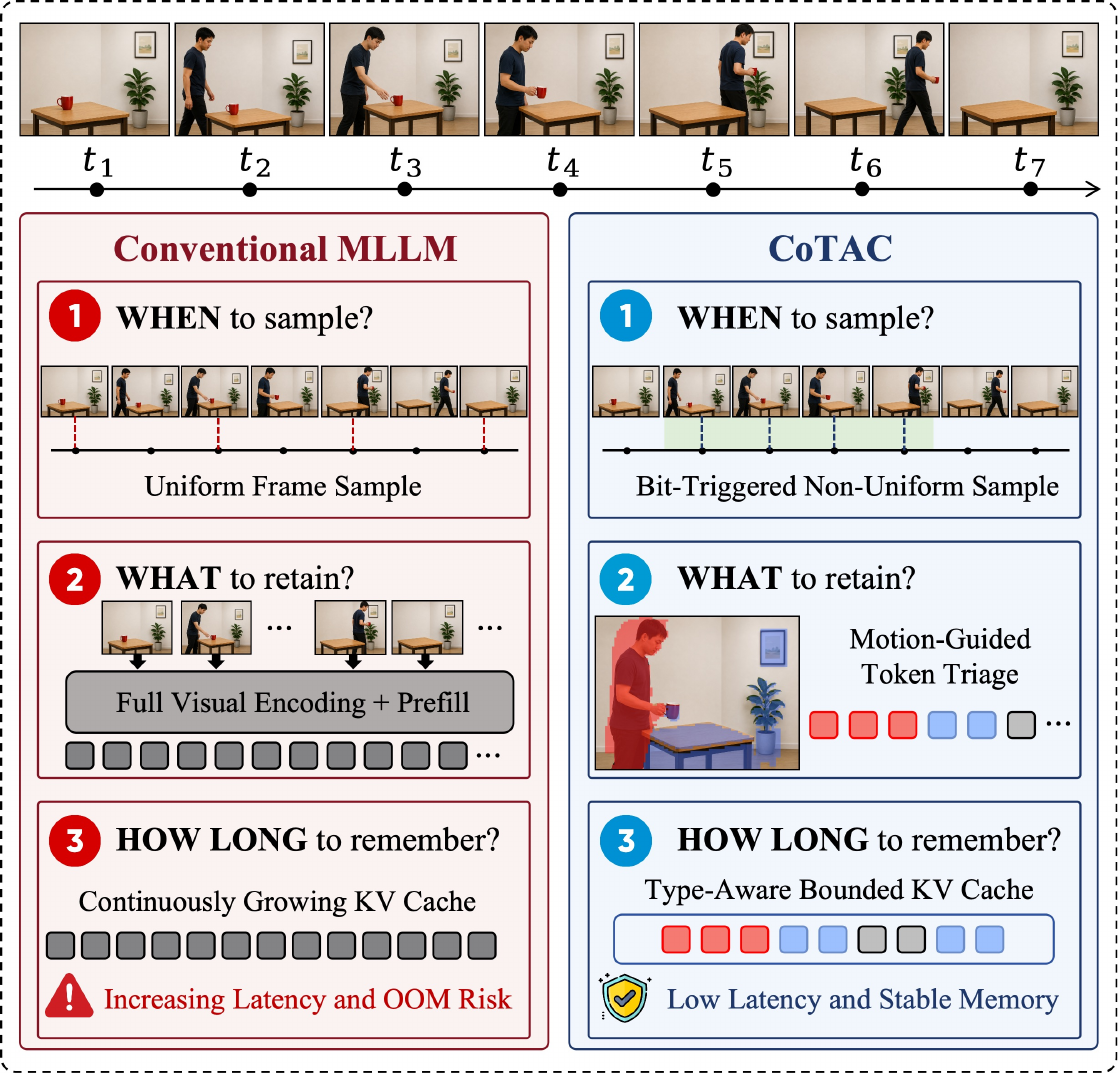}
    \caption{
        Comparison between a conventional streaming MLLM pipeline and CoTAC. CoTAC uses codec priors to guide non-uniform sampling, token triage, and bounded memory management.
    }
    \label{fig:cotac_intro}
\end{figure}

\section{Introduction}
Multimodal large language models (MLLMs) have substantially improved the understanding of events, objects, and temporal relationships in videos~\cite{videochatgpt,videochat,llava_video,qwen2_VL}. However, in streaming scenarios, the continuous accumulation of visual tokens from sampled frames results in unbounded context expansion, which in turn exacerbates prefill latency and GPU memory footprint. Existing visual token compression methods are primarily designed for offline videos and typically rely on full video statistics or access to future frames~\cite{llamavid,chat_univi,moviechat,longva}, making them difficult to apply to streaming scenarios in which both future content and query arrival times are unknown. Meanwhile, emerging applications such as autonomous driving and embodied intelligence impose increasingly stringent requirements on low latency and continuous video processing~\cite{drivelm}.

Recent training-free streaming methods mitigate long-term context growth through KV cache retrieval, eviction, and compression, including context retrieval, segment memory, hierarchical memory, and fixed-budget memory banks~\cite{rekv,livevlm,streamkv,hermes,CausalMem}. However, most of these methods make compression decisions only after visual encoding and prefill, so redundant frames and tokens still incur substantial frontend computation. Moreover, they typically use uniform frame sampling, making the sampling budget insensitive to content changes. Figure~\ref{fig:cotac_intro} illustrates these limitations.
Compressed video bitstreams provide a natural source of lightweight priors for addressing this problem. During video transmission and storage, codecs encode the spatiotemporal redundancy of videos through signals such as frame-level bits and motion vectors. Frame-level bits causally reflect content changes, while motion vectors describe the spatial distribution of local dynamics. CodecSight~\cite{codecsight} has demonstrated that runtime bitstream signals can guide training-free token pruning and KV updates. However, it prunes tokens using motion vectors alone and relies on a fixed-size sliding window, without characterizing token attributes for differentiated management. As a result, it lacks the ability to retain important historical information over video streams of arbitrary length. LLaVA-OneVision-2~\cite{LLaVA-OneVision-2} incorporates codec primitives into video MLLMs, but requires pretrained alignment and global bitrate statistics computed over the complete video, making it an offline and non-causal approach.

These limitations naturally raise the following question: \emph{Can codec priors serve as unified decision signals throughout the entire streaming video understanding pipeline?} To answer this question, we propose CoTAC (Codec-Prior-Guided Token Triage and Compression), a strictly causal, training-free, and plug-and-play framework for streaming video understanding.
Specifically, CoTAC first performs bit-triggered non-uniform sampling. I-frames are always retained as scene anchors, while P-frames are adaptively triggered by accumulated frame bits and retain half of their visual tokens. The remaining token budget regulates P-frame sampling, keeping the long-term visual token rate consistent with uniform frame sampling. It then uses motion vectors to triage the visual tokens of each sampled P-frame into dynamic, static details, and background, and passes the resulting type labels to KV cache compression. Static content is deduplicated across spatially co-located positions over time, dynamic content is temporally deduplicated along pose sequences, and background content is compressed through clustering before being incorporated into static memory. In this way, CoTAC reduces visual encoding and prefill overhead while constraining the long-term KV cache within a fixed budget. The entire pipeline leaves model parameters unchanged and can be directly integrated with LLaVA-OneVision and Qwen3-VL.

Our main contributions are summarized as follows:
\begin{itemize}
    \item We introduce frame-level bits and motion vectors as unified streaming decision priors that jointly address three core questions in streaming video understanding: \emph{when to sample}, \emph{what to retain}, and \emph{how long to remember}.

    \item We propose CoTAC, a strictly causal, training-free, and plug-and-play framework for streaming video understanding. CoTAC uses codec priors to guide temporal non-uniform sampling, token triage, and type-aware KV cache compression, thereby enabling bounded memory management for video streams of arbitrary length.

    \item Extensive experiments demonstrate that CoTAC outperforms training-free methods in accuracy while substantially reducing GPU memory consumption and TTFT. Efficiency analyses and real-time factor measurements validate its ability to continuously process streaming videos.
\end{itemize}

\section{Related Work}
\subsubsection{Streaming Video Token Compression.}

Streaming Video LLMs must continuously process incoming videos under causal constraints and respond to queries arriving at arbitrary times. Existing studies mainly retain historical context through external memory and temporal retrieval~\cite{VideoLLM-online,flash_vstream,dispider}, shorten input sequences through visual token pruning or merging~\cite{fastV,sparseVLM,st_simdiff,VisionZip,tome,llava_prumerge,vicostream}, or control long-term memory overhead through KV cache compression~\cite{rekv,livevlm,streammem,streamkv,mukv,hermes,streamingtom,streamingvlm}. However, these methods typically generate visual features, tokens, or KV states before identifying and removing redundancy, making it difficult to avoid the computational overhead of frontend visual encoding and early prefill. SimpleStream~\cite{simplestream} demonstrates that retaining only the
most recent frames provides a strong sliding-window baseline, but
discarding frames outside the window limits its ability to preserve
long-term historical context. In contrast, CoTAC leverages lightweight priors directly available from the video bitstream to guide frame sampling and token triage before LLM prefill, thereby reducing the number of visual tokens processed by the language model and stored in its KV cache. It further
applies type-aware KV cache management to preserve long-term historical
context within a fixed memory budget.

\subsubsection{Efficient Video Understanding Based on Codec Priors.}

Frame types, bits, residuals, and motion vectors in video bitstreams provide low-cost characterizations of spatio-temporal redundancy. Existing methods have incorporated these signals into bitstream-aware visual representations or the visual interfaces of Video LLMs~\cite{adacodec,cope_videolm,hy_himmel,LLaVA-OneVision-2}. However, they commonly rely on additional training or offline statistics computed over complete videos, limiting their applicability to strictly causal streaming scenarios. CodecSight~\cite{codecsight} performs training-free codec-guided pruning and KV cache reuse, but targets fixed-window anomaly detection on UCF-Crime rather than long-horizon streaming QA. Its KV cache reuse is limited to overlapping windows and does not preserve history beyond the current window. Since neither a public implementation nor results on StreamingBench and OVO-Bench are available, a direct comparison against its reported numbers is infeasible. In contrast, CoTAC jointly uses frame bits, frame types, and motion vectors for sampling, token triage, and type-aware KV cache compression in long-horizon streaming QA.

\begin{figure*}[t]
    \centering
    \includegraphics[width=\textwidth]{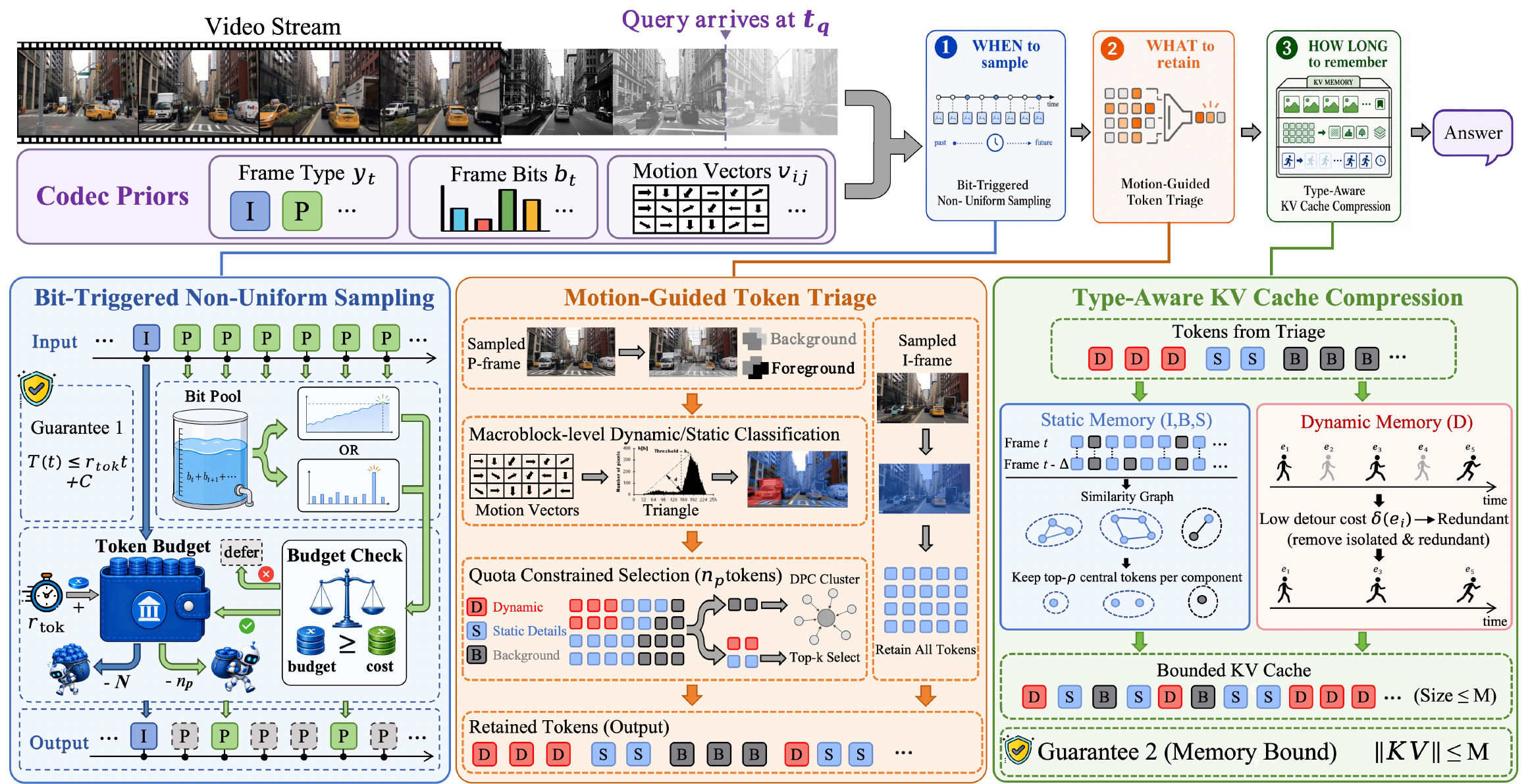}
    \caption{
        Overview of the proposed CoTAC framework.
        CoTAC consists of three cascaded modules: bit-triggered non-uniform
        sampling, motion-guided token triage, and type-aware KV cache compression.
    }
    \label{fig:overview}
\end{figure*}

\section{Proposed Method}
\label{sec:method}

\subsection{Preliminaries and Overview}
Let $\mathcal{V}=\{f_1,f_2,\ldots\}$ denote a theoretically
unbounded video stream whose frames arrive sequentially over
time. A user query may arrive at an unknown time $t_q$, so the
model can only access frames observed before $t_q$, and cannot
rely on future frames or complete-video statistics when
deciding what to keep. Under
uniform frame sampling, each sampled frame produces $N$ visual
tokens. Consequently, both the accumulated visual tokens and
the KV cache grow linearly over time. This increases prefill
latency and eventually exhausts the context window or GPU
memory. Our goal is to match the long-term visual token ingress
rate of a uniform frame sampling baseline. At the same time, we
bound the KV cache and preserve the critical spatiotemporal
information needed for answering user queries.

We propose CoTAC, which exploits prior signals from the
compressed bitstream to assess video redundancy. Specifically,
the frame-level bit count $b_t$ reflects the coding cost of
frame $f_t$, as rate-distortion optimizing encoders allocate
more bits when a frame deviates more from its
prediction, and thus serves as a proxy for the intensity
of its content change relative to the reference frame. The
frame type $y_t \in \{\mathrm{I}, \mathrm{P}\}$ distinguishes
independently coded scene anchors from predictively coded
frames. The motion vector $\mathbf{v}_{ij}$ represents the
local motion at spatial location $(i,j)$, where $i$ and $j$
index the macroblocks of the frame. These codec priors are
naturally generated during video compression and can be
extracted directly from the bitstream with negligible
additional overhead, requiring no
learned or model-specific components. As illustrated in
Figure~\ref{fig:overview}, CoTAC employs these signals in three
cascaded stages: bit-triggered non-uniform sampling, token
triage based on motion vectors, and type-aware KV
cache compression guided by the assigned type labels, thereby
maintaining bounded long-term memory.

\subsection{Bit-Triggered Non-Uniform Sampling}
\label{sec:bit_sampling}

Uniform frame sampling treats static and rapidly changing segments equally, leading to redundant sampling in the former and insufficient sampling in the latter. To address this imbalance, CoTAC adopts different sampling strategies for I-frames and P-frames. Because I-frames are independently coded and contain complete visual information, they are treated as scene anchors, always retained, and assigned all \(N\) visual tokens. In contrast, P-frames encode only incremental changes relative to their reference frames. Therefore, CoTAC raises a sampling request only when either the bit pool reaches its threshold or a burst is detected. The request is approved only when the remaining token budget is sufficient. Each approved P-frame retains \(n_p=N/2\) key tokens. In this way, the P-frame sampling shifts from time to content: instead of asking ``How much time has elapsed since the last sample?'', CoTAC asks ``How much new content has accumulated since the last sample?''

\paragraph{Sampling Request Raising.}
CoTAC uses P-frame bits to determine when a sampling request should be raised. Starting from the beginning of the stream, CoTAC maintains an online cumulative mean \(\bar{b}_t\) and standard deviation \(\sigma_t\) of P-frame bits. Let \(\mathrm{pool}_t\) denote the accumulated bits in the pool after processing frame \(t\). It is updated as
\begin{equation}
    \mathrm{pool}_t = \mathrm{pool}_{t-1} + b_t.
    \label{eq:information_pool}
\end{equation}
The pool threshold is computed from the target token rate. We set \(r_{\mathrm{tok}}\) to match the visual token rate of the uniform frame sampling baseline, for example, \(0.5\,\mathrm{fps}\times N\). Since each sampled P-frame consumes \(n_p\) tokens, the quantity \(n_p/r_{\mathrm{tok}}\) represents the expected time required to allocate sufficient budget for one P-frame. Multiplying this interval by the video frame rate \(f\) and the historical mean P-frame bit count \(\bar{b}_t\) yields the bit pool threshold:
\begin{equation}
    \mathrm{pool}_t
    \geq
    \left(\frac{n_p}{r_{\mathrm{tok}}}\right)
    f\,\bar{b}_t.
    \label{eq:pool_trigger}
\end{equation}
When the accumulated bits reach this threshold, the current P-frame raises a sampling request. Content-rich segments reach the threshold more quickly and raise requests more frequently, whereas slowly changing segments raise requests less often. To capture abrupt changes without waiting for the pool to fill, CoTAC also uses a burst condition. Here, \(k_{\sigma}\) is a sensitivity coefficient that controls how strongly the current frame bit count must deviate from the historical statistics:
\begin{equation}
    b_t > \bar{b}_t + k_{\sigma}\sigma_t.
    \label{eq:burst_trigger}
\end{equation}
If this condition holds, the frame is treated as indicating a scene transition or newly introduced content. Then, a sampling request is immediately raised without waiting for the bit pool to reach its threshold.

\paragraph{Sampling Request Approval.}
After a P-frame raises a sampling request, CoTAC checks whether the remaining token budget is sufficient. The request is approved only when at least \(n_p\) tokens are available. Once approved, the current P-frame is sampled, \(n_p\) tokens are deducted, and the bit pool is reset to zero.

The token budget is continuously replenished at rate \(r_{\mathrm{tok}}\) to match the long-term token consumption of the uniform sampling baseline. Each I-frame consumes \(N\) tokens and is always sampled as a scene anchor, even when the remaining budget is insufficient. This may temporarily make the budget negative, and subsequent P-frame requests are postponed until the deficit is recovered.

We use \(C\) to denote the maximum temporary deficit caused by mandatory I-frame sampling. Consequently, the cumulative number of admitted visual tokens \(T(t)\) at time \(t\) satisfies
\begin{equation}
    T(t) \leq r_{\mathrm{tok}}\,t + C,
    \label{eq:token_bound}
\end{equation}
thereby keeping the long-term token rate aligned with the uniform sampling baseline.

\subsection{Motion-Guided Token Triage}
\label{sec:token_triage}

For each approved P-frame, CoTAC further determines which \(n_p\)
tokens should be retained. We divide the frame content into three
categories: dynamic, static details, and background. For each
macroblock \((i,j)\), its local texture score is obtained by
mean-pooling the pixel-wise spatial-gradient magnitudes within the
macroblock. CoTAC uses the local texture score together with the motion
vector \(\mathbf{v}_{ij}\) to assign a type label to each macroblock,
producing the dynamic, static-detail, and background regions
\(\mathcal{D}\), \(\mathcal{S}\), and \(\mathcal{B}\), respectively.
The resulting macroblock labels are then pooled to the token level to
guide the selection of \(n_p\) visual tokens.

\paragraph{Motion-Based Dynamic and Static Classification.}
We first use local texture scores to separate candidate foreground
regions from low-information background. Macroblocks whose texture
scores fall within the top \(30\%\) are retained as the candidate
foreground set \(\mathcal{F}\), while the remaining low-texture
macroblocks are assigned directly to the background set
\(\mathcal{B}\). CoTAC then classifies the candidate foreground
macroblocks using their motion vectors \(\mathbf{v}_{ij}\). Since the
motion-vector magnitudes typically follow a unimodal distribution, we
apply the Triangle method~\cite{triangle} to adaptively determine the
separation threshold. Foreground macroblocks above the threshold are
assigned to the dynamic set \(\mathcal{D}\), while the remaining
macroblocks are assigned to the static-detail set \(\mathcal{S}\).

\paragraph{Within-Budget Token Selection.}
Once macroblock-level classification is completed, we pool the resulting labels onto the MLLM token grid to obtain a type label for each visual token. Let \(n_{\mathrm{bg}}\) denote the number of background representatives. We apply density peaks clustering~\cite{dpc} to the background token embeddings based on their cosine similarity and retain \(n_{\mathrm{bg}}\) cluster representatives. The remaining \(n_p - n_{\mathrm{bg}}\) tokens are allocated to the dynamic and static tokens in proportion to their counts. Within each type, tokens are ranked by attention saliency, and the top-ranked tokens are retained according to the allocated quota.

\subsection{Type-Aware KV Cache Compression}
\label{sec:type_aware_kv}

After token selection, the retained visual tokens are written into the KV cache while preserving their assigned type labels. CoTAC then organizes the cached visual tokens into static memory and dynamic memory. The static memory contains I-frame tokens, P-frame static-detail tokens and background representatives, whereas the dynamic memory contains dynamic tokens from P-frames. The dynamic memory is further organized into multiple actions, each represented as a temporally ordered pose sequence. Since the two memories exhibit different redundancy patterns, CoTAC applies different compression operators to them. For static memory, spatially co-located deduplication removes repeated content across frames. For dynamic memory, pose sequence compression removes redundant intermediate poses within each action while preserving key transitions and endpoints. When the total cache size exceeds the predefined maximum size \(M\), the required reduction is distributed between the static and dynamic memories in proportion to their current sizes. The corresponding compression operators are then applied to keep KV usage bounded throughout long video streams.

\paragraph{Static Memory Compression.}
Static tokens are first grouped according to their spatial positions. For the tokens at the same position, we construct a similarity graph in which two tokens \(x\) and \(y\) are connected when
\begin{equation}
    \operatorname{sim}(x,y)
    =
    \frac{\phi_x^{\top}\phi_y}
    {\lVert\phi_x\rVert_2\lVert\phi_y\rVert_2}
    >
    \tau_s,
\end{equation}
where \(\phi_x\) and \(\phi_y\) denote their token embeddings, and \(\tau_s\) is the similarity threshold. Each connected component forms a cluster. Within each cluster, the centrality of token \(x\) is defined as
\begin{equation}
    \operatorname{cent}(x)
    =
    \sum_{\substack{y\neq x}}
    \operatorname{sim}(x,y),
    \label{eq:static_centrality}
\end{equation}
which measures its overall similarity to the other tokens in the cluster. The tokens are ranked in descending order of centrality. For a cluster containing \(m\) tokens, the top \(\lceil \rho \cdot m\rceil\) tokens are retained, where \(\rho\in(0,1)\) is the retention ratio. If further reduction is required, the remaining tokens are removed in ascending order of attention saliency.

\paragraph{Dynamic Memory Compression.}
As defined above, the dynamic memory consists of multiple actions, each represented as a temporally ordered pose sequence \(\{e_1,\ldots,e_L\}\). For each sampled frame, all dynamic tokens jointly form a pose \(e_i\), whose descriptor \(\mathbf{d}_{e_i}\) is obtained by mean pooling their ViT features. To organize poses into actions, each new pose is compared with the running mean descriptor of every existing pose sequence. If the highest descriptor similarity exceeds a predefined threshold, the pose is assigned to the corresponding sequence and its mean descriptor is updated. Otherwise, a new action is created with the current pose as its first element.

Pose sequence compression proceeds in three stages. First, actions consisting of a single pose (\(L=1\)) are removed. Our empirical observations show that such actions lack temporal context and subsequent development and therefore typically correspond to noise. Second, for each action with \(L>2\), redundant intermediate poses are identified according to their detour costs. We define the dissimilarity between two poses \(e_i\) and \(e_j\) as
\begin{equation}
    d(e_i,e_j)
    =
    1-
    \frac{
        \mathbf{d}_{e_i}^{\top}\mathbf{d}_{e_j}
    }{
        \lVert\mathbf{d}_{e_i}\rVert_2
        \lVert\mathbf{d}_{e_j}\rVert_2
    },
    \label{eq:pose_dissimilarity}
\end{equation}
where \(\mathbf{d}_{e_i}\) and \(\mathbf{d}_{e_j}\) are the descriptors of poses \(e_i\) and \(e_j\). For an intermediate pose \(e_i\), where \(1<i<L\), its detour cost is defined as
\begin{equation}
    \delta(e_i)
    =
    \max\Bigl(
        0,\,
        d(e_{i-1},e_i)
        +
        d(e_i,e_{i+1})
        -
        d(e_{i-1},e_{i+1})
    \Bigr).
    \label{eq:detour_cost}
\end{equation}
A smaller \(\delta(e_i)\) indicates that \(e_i\) is more redundant with its neighboring poses. At each step, the intermediate pose with the smallest current detour cost is removed, while the two endpoints of each pose sequence are retained. Third, if further compression is required, entire actions are removed in ascending order of their pose sequence lengths. Overall, pose sequence compression preferentially removes isolated actions and predictable intermediate poses while preserving the main temporal evolution of each action.

\paragraph{Unified Compression Control.}
Let \(T\) denote the current total cache size and \(M\) the predefined maximum size. When \(T>M\), the required compression is distributed between the static and dynamic memories in proportion to their current sizes. Each memory is then compressed using its corresponding strategy. After compression, RoPE reindexing is applied to the retained tokens to maintain consistent positional encoding. This process keeps the KV cache size bounded throughout long video streams, ensuring that \(\|\mathrm{KV}\| \le M\).

\section{Experiments}
\label{sec:experiments}
\newcommand{\methodrow}{%
    \midrule
}

\newcommand{\metricdelta}[2]{%
    #1\,\textnormal{(#2)}%
}
\renewcommand{\bestmetricdelta}[2]{%
    \textbf{#1}\,\textbf{(#2)}%
}

\subsection{Experimental Setup}
\label{sec:experimental_setup}

\paragraph{Models and Baselines.}
We evaluate CoTAC on two representative open-source MLLM backbones:
LLaVA-OneVision-7B~\cite{LLaVA-OneVision-7B} and Qwen3-VL-8B~\cite{Qwen3-VL-8B}. CoTAC requires neither modifications to the model parameters nor additional training. To align the per-frame token granularity across the two backbones, each frame processed by Qwen3-VL-8B is resized to produce 196 visual tokens. We mainly compare CoTAC with training-free KV management methods, including ReKV~\cite{rekv}, HERMES~\cite{hermes}, and CausalMem~\cite{CausalMem}. In addition, we report the results of LLaVA-OneVision-2-8B in codec mode~\cite{LLaVA-OneVision-2}, which serves as a reference for bitstream-based methods that require pretrained alignment and complete-video bitrate statistics.

\paragraph{Benchmarks.}
Streaming video understanding is evaluated on StreamingBench~\cite{StreamingBench} and OVO-Bench~\cite{OVO-Bench}, which cover real-time understanding and retrospective reasoning.
Offline capability is evaluated on the short-video benchmark
MVBench~\cite{MVBench}, as well as the long-video benchmarks
Video-MME~\cite{Video-MME} and EgoSchema~\cite{Egoschema}.
Video-MME is evaluated without subtitles. All benchmarks consist of multiple-choice questions and collectively cover videos of different durations and diverse temporal reasoning requirements.

\paragraph{Implementation Details.}
The KV cache budget is fixed to \(M=6000\).
The target token rate \(r_{\mathrm{tok}}\) is aligned with the corresponding uniform-sampling baseline:
\(0.5\) fps for LLaVA-OneVision-7B and
\(2\) fps for Qwen3-VL-8B,
ensuring comparable long-term token consumption across methods.
Videos are processed causally in 16-frame chunks.
If a query arrives within a chunk, the chunk is truncated at the query timestamp to prevent the model from accessing future frames.
Frame-level bit counts and macroblock-level motion vectors are extracted during decoding using PyNvVideoCodec.
All accuracy experiments can be completed on one RTX 3090 GPU. All efficiency experiments are conducted on a single A100 GPU using FP16 inference and greedy decoding.

\begin{table*}[t]
    \centering
    \begingroup
    \small
    \setlength{\tabcolsep}{3pt}
    \renewcommand{\arraystretch}{0.90}

    \begin{tabular}{@{}
        >{\raggedright\arraybackslash}p{0.24\textwidth}
        >{\centering\arraybackslash}p{0.08\textwidth}
        >{\centering\arraybackslash}p{0.16\textwidth}
        >{\centering\arraybackslash}p{0.16\textwidth}
        >{\centering\arraybackslash}p{0.16\textwidth}
        >{\centering\arraybackslash}p{0.16\textwidth}
        @{}}
        \toprule

        \multirow{2}{*}{\textbf{Model}}
        & \multirow{2}{*}{\textbf{\#Frames}}
        & \multicolumn{1}{c}{\textbf{StreamingBench}}
        & \multicolumn{3}{c}{\textbf{OVO-Bench}} \\

        \cmidrule(lr){3-3}
        \cmidrule(lr){4-6}

        &
        & \textbf{Real-Time}
        & \textbf{Real-Time}
        & \textbf{Backward}
        & \textbf{Avg.} \\

        \midrule
        \rowcolor{TableGroupGray}
        \multicolumn{6}{c}{\textbf{Proprietary MLLMs}} \\

        Gemini 1.5 Pro
        & 1 fps
        & 75.69
        & 69.32
        & 62.54
        & 66.41 \\

        GPT-4o
        & 64
        & 73.28
        & 64.46
        & 60.75
        & 62.87 \\

        \midrule
        \rowcolor{TableGroupGray}
        \multicolumn{6}{c}{\textbf{Open-source Offline MLLMs}} \\

        Qwen2-VL-7B
        & 64
        & 69.04
        & 60.65
        & 48.58
        & 54.62 \\

        InternVL-V2-8B
        & 16
        & 63.72
        & 60.73
        & 44.00
        & 52.37 \\

        LLaVA-OV2-8B (frame)
        & 256
        & 76.71
        & 69.31
        & 44.74
        & 57.03 \\

        LLaVA-OV2-8B (codec)
        & 256
        & 70.90
        & 61.07
        & 40.65
        & 50.86 \\

        \midrule
        \rowcolor{TableGroupGray}
        \multicolumn{6}{c}{\textbf{Open-source Online MLLMs}} \\

        Flash-VStream-7B
        & --
        & 23.23
        & 29.86
        & 25.35
        & 27.61 \\

        VideoLLM-online-8B
        & 2 fps
        & 35.99
        & 20.79
        & 17.73
        & 19.26 \\

        Dispider-7B
        & 1 fps
        & 67.63
        & 54.55
        & 36.06
        & 45.31 \\

        TimeChat-Online-7B
        & 1 fps
        & 75.36
        & 61.90
        & 41.70
        & 51.80 \\

        StreamForest-7B
        & 1 fps
        & 77.26
        & 61.20
        & 52.02
        & 56.61 \\

        \midrule
        \rowcolor{TableGroupGray}
        \multicolumn{6}{c}{\textbf{Training-free Offline-to-Online Methods}} \\

        LLaVA-OV-7B
        & 64
        & 71.34
        & 63.06
        & 43.64
        & 53.35 \\

        \quad + ReKV
        & 0.5 fps
        & \metricdelta{69.22}{-2.12}
        & \metricdelta{57.33}{-5.73}
        & \metricdelta{44.16}{+0.52}
        & \metricdelta{50.75}{-2.60} \\

        \quad + HERMES (6K tokens)
        & 0.5 fps
        & \metricdelta{72.63}{+1.29}
        & \metricdelta{65.07}{+2.01}
        & \bestmetricdelta{48.80}{+5.16}
        & \metricdelta{56.94}{+3.59} \\

        \quad + CausalMem (6K tokens)
        & 0.5 fps
        & \metricdelta{73.75}{+2.41}
        & \metricdelta{65.14}{+2.08}
        & \metricdelta{48.15}{+4.51}
        & \metricdelta{56.64}{+3.29} \\

        \rowcolor{TableHighlightBlue}
        \quad + \textbf{CoTAC (6K tokens)}
        & 0.5 fps
        & \bestmetricdelta{74.62}{+3.28}
        & \bestmetricdelta{68.94}{+5.88}
        & \metricdelta{46.22}{+2.58}
        & \bestmetricdelta{57.58}{+4.23} \\

        \midrule

        Qwen3-VL-8B
        & 2 fps
        & 78.92
        & 68.64
        & 47.03
        & 57.84 \\

        \quad + HERMES (6K tokens)
        & 2 fps
        & \metricdelta{81.32}{+2.40}
        & \metricdelta{73.21}{+4.57}
        & \metricdelta{46.78}{-0.25}
        & \metricdelta{60.00}{+2.16} \\

        \rowcolor{TableHighlightBlue}
        \quad + \textbf{CoTAC (6K tokens)}
        & 2 fps
        & \bestmetricdelta{81.96}{+3.04}
        & \bestmetricdelta{74.59}{+5.95}
        & \bestmetricdelta{50.05}{+3.02}
        & \bestmetricdelta{62.32}{+4.48} \\

        \bottomrule
    \end{tabular}
    \endgroup

    \caption{
        Comparison on StreamingBench and OVO-Bench (\%).
        Best results within each backbone group are bolded.
        Numbers in parentheses denote absolute percentage-point changes
        relative to the corresponding uncompressed backbone baseline.
    }
    \label{tab:streaming_results}
\end{table*}

\subsection{Accuracy Evaluation}
\label{sec:accuracy_evaluation}

\paragraph{Streaming Video Understanding.}

Table~\ref{tab:streaming_results} presents the results on StreamingBench and OVO-Bench. CoTAC achieves the best average performance among the compared training-free methods on both LLaVA-OneVision-7B and Qwen3-VL-8B. With LLaVA-OneVision-7B as the backbone, CoTAC obtains \(74.62\%\) and \(57.58\%\) on the two benchmarks, respectively, and remains competitive with models specifically trained for online video understanding without requiring any additional training.

CoTAC also outperforms the codec mode of LLaVA-OneVision-2, which relies on pretrained codec alignment and global bitrate statistics. This result indicates that codec priors do not necessarily need to be incorporated through costly training, local and causal codec signals can also effectively guide the allocation of a limited visual-token budget at runtime. In addition, the long-term visual-token ingress rate of CoTAC remains aligned with that of the fixed-frame-rate baseline. Therefore, its performance gains do not come from additional sampling budgets, but from the adaptive preservation of critical content: preferentially observing moments with substantial visual changes, retaining dynamic subjects and discriminative static details, and compressing repetitive background information. As a result, CoTAC preserves critical spatiotemporal evidence more effectively under a bounded-memory setting.

\begin{table}[t]
    \centering
    \begingroup
    \small
    \setlength{\tabcolsep}{1.5pt}
    \renewcommand{\arraystretch}{0.90}

    \begin{tabularx}{\columnwidth}{@{}
        L{0.35\columnwidth}
        *{4}{>{\centering\arraybackslash}X}
    @{}}
        \toprule

        \multirow{2}{*}{\textbf{Model}}
        & \multirow{2}{*}{\textbf{\#F}}
        & \multirow{2}{*}{\textbf{MV}}
        & \multirow{2}{*}{\textbf{Ego}}
        & \textbf{VMME} \\

        \cmidrule(lr){5-5}

        &
        &
        &
        & \textbf{Avg.} \\

        \midrule
        \rowcolor{TableGroupGray}
        \multicolumn{5}{c}{\textbf{Open-source Offline MLLMs}} \\

        LLaVA-Video-7B
        & 32
        & 58.60
        & 57.30
        & 63.30 \\

        Qwen2-VL-7B
        & 64
        & 67.00
        & 66.70
        & 63.30 \\

        InternVL-V2-8B
        & 16
        & 65.80
        & --
        & 56.30 \\

        LLaVA-OV2-8B
        & 256
        & 64.85
        & 70.40
        & 62.26 \\

        \midrule
        \rowcolor{TableGroupGray}
        \multicolumn{5}{c}{\textbf{Open-source Online MLLMs}} \\

        Dispider-7B
        & 1 fps
        & --
        & 55.60
        & 57.20 \\

        TimeChat-Online-7B
        & 1 fps
        & 75.36
        & 61.90
        & 53.22 \\

        StreamForest-7B
        & 1 fps
        & 70.20
        & --
        & 61.40 \\

        \midrule
        \rowcolor{TableGroupGray}
        \multicolumn{5}{c}{\textbf{Training-free Offline-to-Online Methods}} \\

        LLaVA-OV-7B
        & 64
        & 57.02
        & 59.93
        & 57.67 \\

        \quad + ReKV
        & 0.5 fps
        & 56.83
        & 60.70
        & 57.74 \\

        \quad + HERMES (6K)
        & 0.5 fps
        & 56.95
        & 60.23
        & 58.44 \\

        \rowcolor{TableHighlightBlue}
        \quad + \textbf{CoTAC (6K)}
        & 0.5 fps
        & \textbf{57.25}
        & \textbf{64.00}
        & \textbf{58.54} \\

        \midrule

        Qwen3-VL-8B
        & 2 fps
        & \textbf{68.60}
        & 68.80
        & \textbf{64.50} \\

        \rowcolor{TableHighlightBlue}
        \quad + \textbf{CoTAC (6K)}
        & 2 fps
        & 65.72
        & \textbf{70.80}
        & 64.00 \\

        \bottomrule
    \end{tabularx}
    \endgroup

    \caption{
        Offline video understanding results (\%).
        MV, Ego, and VMME denote MVBench, EgoSchema, and
        Video-MME without subtitles.
        Best results within each backbone group are bolded.
        ``--'' denotes unavailable results.
    }
    \label{tab:offline_results}
\end{table}

\paragraph{Offline Video Understanding.}

Table~\ref{tab:offline_results} evaluates whether the streaming-oriented compression mechanism of CoTAC degrades the original offline video understanding capability of the backbone models. On LLaVA-OneVision-7B, CoTAC consistently outperforms the uncompressed baseline and HERMES in the overall offline evaluation. On Qwen3-VL-8B, CoTAC largely preserves the original Video-MME performance and improves the result on EgoSchema, while exhibiting a moderate decrease on MVBench. Nevertheless, using only a bounded 6K KV memory, CoTAC still maintains competitive offline performance and outperforms LLaVA-OneVision-2-8B in codec mode.

These results indicate that CoTAC is not tied to a specific visual encoder, token layout, or language-model architecture, and can largely preserve offline reasoning capability under a bounded-memory budget.

\subsection{Efficiency Analysis}
\label{sec:efficiency_analysis}

\begin{figure*}[t]
    \centering
    \includegraphics[width=\textwidth]{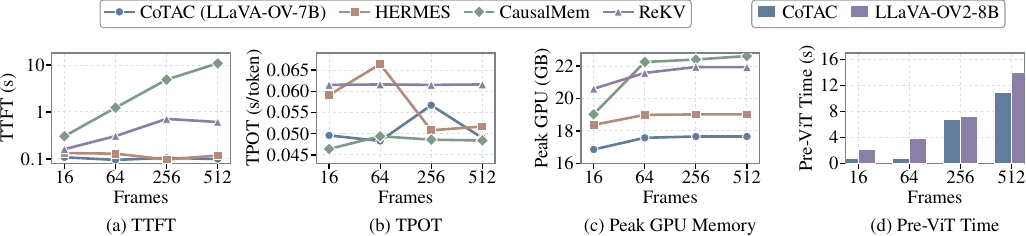}
    \caption{
        Efficiency under different stream lengths.
        (a) TTFT.
        (b) TPOT.
        (c) Peak GPU memory.
        (d) Pre-ViT processing time.
        Lower values indicate better efficiency for all four metrics.
    }
    \label{fig:efficiency}
\end{figure*}

\paragraph{Memory and Latency Scalability.}
Figures~\ref{fig:efficiency}(a)--(c) compare CoTAC with representative streaming methods in terms of peak GPU memory, time to first token (TTFT), and time per output token (TPOT) under different input stream lengths.

As the number of input frames increases, the peak GPU memory consumption of CoTAC remains stable after the KV cache reaches its prescribed limit, which is consistent with its bounded-memory property. CoTAC also maintains low TTFT and TPOT across different stream lengths, preventing the query-time prefill cost from increasing indefinitely with video duration. Under the same 6K KV budget, CoTAC reduces peak GPU memory by up to \(8.3\%\) and TTFT by up to \(26.4\%\) compared with HERMES, the most efficient competing method in our evaluation.

\paragraph{Codec-Prior Processing Overhead.}
As shown in Figure~\ref{fig:efficiency}(d), the frontend operations of CoTAC, including codec-prior extraction, frame triggering, and token triage, introduce only limited additional overhead. The processing time increases slowly as the stream length grows, indicating that these operations remain lightweight under longer video inputs. Across all tested stream lengths, CoTAC is consistently faster than the codec preprocessing pipeline of LLaVA-OneVision-2. This result shows that codec priors can be used directly as runtime decision signals without incurring the higher cost of constructing codec-aligned visual inputs through an offline preprocessing pipeline.

\paragraph{Real-Time Processing Capability.}
We measure the real-time factor as
\(\mathrm{RTF}=T_{\mathrm{proc}}/T_{\mathrm{video}}\), where
\(T_{\mathrm{video}}\) is the duration of the processed video and \(T_{\mathrm{proc}}\) is the corresponding processing time, including
video decoding, codec-prior extraction, frame triggering, token triage,
ViT encoding, LLM prefill, and KV cache compression. Using LLaVA-OneVision-7B
on a single A100 GPU with a batch size of \(1\), CoTAC achieves an RTF of
\(0.429\) over a 512-second steady-state interval after the KV cache reaches
its 6K-token budget. This value is below \(1.0\), indicating that the
streaming pipeline can continuously keep pace with incoming video content.

\subsection{Ablation Studies}
\label{sec:ablation_studies}

We conduct ablation studies on LLaVA-OneVision-7B to evaluate bit-triggered non-uniform sampling and the joint compression module consisting of token triage and type-aware KV management. All variants are evaluated on OVO-Bench, and the results are summarized in Table~\ref{tab:ablation}.

\begin{table}[t]
    \centering
    \begingroup
    \small
    \setlength{\tabcolsep}{3.0pt}
    \renewcommand{\arraystretch}{0.90}

    \begin{tabularx}{\columnwidth}{@{}
        >{\raggedright\arraybackslash}X
        >{\centering\arraybackslash}p{0.17\columnwidth}
        >{\centering\arraybackslash}p{0.18\columnwidth}
        >{\centering\arraybackslash}p{0.11\columnwidth}
    @{}}
        \toprule

        \textbf{Variant}
        & \textbf{Real-Time}
        & \textbf{Backward}
        & \textbf{Avg.} \\

        \midrule

        \rowcolor{TableHighlightBlue}
        \textbf{Full CoTAC}
        & \textbf{68.94}
        & \textbf{46.22}
        & \textbf{57.58} \\

        - Non-Uniform Sampling
        & 65.36
        & 45.32
        & 55.34 \\

        - Triage \& TA-KV Comp.
        & 58.92
        & 45.29
        & 52.10 \\

        \bottomrule
    \end{tabularx}
    \endgroup

    \caption{
        Ablation studies on OVO-Bench with LLaVA-OV-7B as the backbone (\%).
        ``TA-KV Comp.'' denotes type-aware KV cache compression.
    }
    \label{tab:ablation}
\end{table}

\paragraph{Bit-Triggered Non-Uniform Sampling.}
We first replace bit-triggered non-uniform sampling with uniform \(0.5\)-fps sampling while maintaining approximately the same average visual-token budget. As shown in Table~\ref{tab:ablation}, uniform sampling decreases the average score from \(57.58\%\) to \(55.34\%\). Since the total token consumption remains nearly unchanged, this result suggests that the performance gain comes from jointly using frame-level bits to identify moments of substantial content change and applying differentiated token-retention strategies to different frame types, thereby improving the accuracy without increasing the long-term token budget.

\paragraph{Token Triage and Type-Aware KV Cache Compression.}
While keeping non-uniform sampling unchanged, we jointly remove token triage and type-aware KV cache compression. The model no longer distinguishes among dynamic entities, static details, and background. Instead, visual tokens are selected globally according to self-attention saliency, and the KV cache is managed using a unified cosine-similarity rule. The average score decreases substantially from \(57.58\%\) to \(52.10\%\), demonstrating that the proposed token triage provides a semantic basis for KV cache management and the proposed type-aware KV cache compression is essential for preserving critical spatio-temporal evidence.

\section{Conclusion}
\label{sec:conclusion}

This paper presented CoTAC, a training-free framework for streaming video understanding driven by compressed-video bitstream priors. CoTAC exploits frame-level bit counts and macroblock-level motion vectors to jointly guide temporal non-uniform sampling, spatial token triage, and type-aware KV compression. By coordinating these three stages, CoTAC regulates the visual-token ingress rate while keeping the long-term KV cache stably bounded within a prescribed budget. Extensive experiments demonstrate that CoTAC maintains stable GPU memory consumption and low response latency as the video stream grows. Its real-time factor remains substantially below 1.0, demonstrating the potential of codec priors as lightweight decision signals for deploying MLLMs in continuous video-stream processing.

\bibliography{aaai2027}

\clearpage
\appendix
\setcounter{secnumdepth}{1}

\section{Implementation Details and Assumptions}
\label{app:implementation}

\subsection{Causal Codec Scope}
\label{app:causal_codec}

CoTAC treats a frame as available only after it has been output by the
decoder. At time \(t\), the system may access the current decoded frame,
its frame-level bit count, frame type, and motion vectors, together with
states accumulated from previously available frames. The bit statistics,
bit pool, and token budget are updated sequentially. Future frames,
complete-video bitrate curves, future GOP boundaries, two-pass encoding
statistics, and other sequence-level information are never used.

For evaluation efficiency, codec metadata may be extracted before model
inference. During evaluation, the cached metadata are replayed
chronologically and truncated at the query timestamp \(t_q\); therefore,
pre-extraction does not change the information available to the method.
All main experiments use the native codec configuration and native GOP
structure of each benchmark video without re-encoding or imposing a
fixed GOP length.

\paragraph{Treatment of P- and B-frames.}
At the frame-type extraction stage, CoTAC uses the packet key-frame
flag to distinguish I-frames from non-I frames. Consequently, P- and
B-frames are merged into the same non-I category and follow the same
processing path for frame sampling, token triage, and KV-cache
management. For motion priors, the implementation reads only the
list-0 motion vectors (\texttt{mv0}), which are used as
forward-reference motion vectors, and does not use the list-1 motion
vectors (\texttt{mv1}) that may provide backward-reference information
for B-frames. Therefore, B-frames are processed in the same manner as
P-frames without explicitly exploiting their bidirectional prediction
structure. For notational simplicity, the main paper refers to this
shared non-I-frame branch as the P-frame branch.

\subsection{End-to-End Streaming Procedure}
\label{app:streaming_procedure}

Algorithm~\ref{alg:cotac} summarizes the complete streaming procedure.
For compactness, \textsc{ViT}, \textsc{Trigger}, \textsc{PatchTriage},
\textsc{PoolToTokens}, \textsc{AssignTypes}, \textsc{SelectTokens},
and \textsc{Cmp} denote visual encoding, bit-triggered sampling,
patch-level triage, patch-to-token label pooling, token-type assignment,
type-aware token selection, and memory compression, respectively.
\textsc{SelectTokens} further encapsulates background representative
selection, quota allocation, and within-type attention ranking.
Consistent with the 16-frame chunked execution described in the main
paper, KV cache compression is checked every \(K_c\) sampled frames
(Table~\ref{tab:memory_hparams}).

\begin{figure}[!t]
    \centering
    \begin{minipage}{\columnwidth}

        \refstepcounter{algorithm}
        \label{alg:cotac}

        \hrule height 0.7pt

        \noindent
        \textbf{Algorithm \thealgorithm}\;
        Causal CoTAC Streaming Inference
        \par
        \hrule height 0.35pt

        \small
        \algrenewcommand\algorithmicindent{0.65em}

        \begin{algorithmic}[1]

            \Require stream
            $\mathcal{F}_{\leq t_q}
            =\{f_t,b_t,y_t,\mathbf{v}^{(0)}_t\}_{t=1}^{t_q}$;
            frame rate $f$;
            rate $r_{\mathrm{tok}}$

            \Require quotas $N,n_p,n_{\mathrm{bg}}$;
            limits $C,M,K_c$;
            thresholds $\tau_f,\tau_s$

            \State $p,c,t_{\mathrm{prev}},s\gets0$;
            $\mathcal{K}^{S},\mathcal{K}^{D},\mathcal{Q}\gets\emptyset$;
            $\mathcal{H}_b\gets\Call{InitStats}{}$

            \For{$t=1,\ldots,t_q$}

                \State $c\gets\min\{C,\,
                c+r_{\mathrm{tok}}(t-t_{\mathrm{prev}})/f\}$;
                $t_{\mathrm{prev}}\gets t$

                \If{$y_t=\mathrm{I}$}

                    \State $\mathcal{A}_t\gets\Call{ViT}{f_t}$;
                    $\mathcal{K}^{S}\gets
                    \Call{Append}{\mathcal{K}^{S},\mathcal{A}_t}$

                    \State $p\gets0$;
                    $c\gets c-N$;
                    $s\gets s+1$

                \Else

                    \State $p\gets p+b_t$;
                    $z\gets
                    \Call{Trigger}{
                        p,b_t,\mathcal{H}_b,r_{\mathrm{tok}},n_p
                    }$

                    \State $\mathcal{H}_b\gets
                    \Call{UpdateStats}{\mathcal{H}_b,b_t}$

                    \If{$z\land c\geq n_p$}

                        \State $\boldsymbol{\ell}^{\mathrm{patch}}_t
                        \gets\Call{PatchTriage}{
                            f_t,\mathbf{v}^{(0)}_t
                        }$

                        \State $\boldsymbol{\ell}^{\mathrm{tok}}_t
                        \gets\Call{PoolToTokens}{
                            \boldsymbol{\ell}^{\mathrm{patch}}_t
                        }$

                        \State $\mathbf{X}_t\gets\Call{ViT}{f_t}$

                        \State $(\mathbf{X}^{D}_t,\mathbf{X}^{S}_t,
                        \mathbf{X}^{B}_t)\gets
                        \Call{AssignTypes}{
                            \mathbf{X}_t,
                            \boldsymbol{\ell}^{\mathrm{tok}}_t
                        }$

                        \State $(\widetilde D_t,\widetilde S_t,
                        \widetilde B_t)\gets
                        \Call{SelectTokens}{
                            \mathbf{X}^{D}_t,\mathbf{X}^{S}_t,
                            \mathbf{X}^{B}_t,n_p,n_{\mathrm{bg}}
                        }$

                        \State $\mathcal{K}^{S}\gets
                        \Call{Append}{
                            \mathcal{K}^{S},
                            \widetilde S_t,\widetilde B_t
                        }$

                        \If{$|\widetilde D_t|>0$}

                            \State $e_t\gets\Call{Pose}{\widetilde D_t}$;
                            $\mathcal{Q}\gets
                            \Call{AssignSeq}{e_t,\mathcal{Q},\tau_f}$

                            \State $\mathcal{K}^{D}\gets
                            \Call{Append}{
                                \mathcal{K}^{D},\widetilde D_t
                            }$

                        \EndIf

                        \State $p\gets0$;
                        $c\gets c-n_p$;
                        $s\gets s+1$

                    \EndIf

                \EndIf

                \State $T\gets|\mathcal{K}^{S}|+|\mathcal{K}^{D}|$

                \If{$s>0 \land (s \bmod K_c = 0) \land T>M$}

                    \State $R\gets T-M$;
                    $R_S\gets
                    \operatorname{round}
                    (R|\mathcal{K}^{S}|/T)$;
                    $R_D\gets R-R_S$

                    \State $\mathcal{K}^{S}\gets
                    \Call{CmpStatic}{
                        \mathcal{K}^{S},R_S,\tau_s
                    }$

                    \State $(\mathcal{K}^{D},\mathcal{Q})\gets
                    \Call{CmpDynamic}{
                        \mathcal{K}^{D},\mathcal{Q},R_D
                    }$

                    \State $(\mathcal{K}^{S},\mathcal{K}^{D})\gets
                    \Call{Reindex}{
                        \mathcal{K}^{S},\mathcal{K}^{D}
                    }$

                \EndIf

            \EndFor

            \State \Return
            $\Call{MergeByTime}{
                \mathcal{K}^{S},\mathcal{K}^{D}
            }$

        \end{algorithmic}

        \hrule height 0.7pt

    \end{minipage}
\end{figure}

\subsection{I-Frame Density and Budget Feasibility}
\label{app:iframe_feasibility}

CoTAC retains every I-frame as a scene anchor. Let \(I(t)\) denote the
number of I-frames observed by time \(t\), and let \(N\) be the number of
visual tokens retained for each I-frame. The cumulative mandatory anchor
tokens are
\begin{equation}
    A_I(t)=N I(t).
\end{equation}
Given target token rate \(r_{\mathrm{tok}}\) and maximum temporary
deficit \(C\), the credit bucket caps accumulated surplus
credit at \(C\) while allowing mandatory I-frame anchors to incur a
temporary deficit that is repaid before subsequent P-frames are
admitted. Hence, the long-term ingress budget is feasible when
\begin{equation}
    N I(t)
    \leq
    r_{\mathrm{tok}}t+C.
    \label{eq:iframe_feasibility}
\end{equation}

The native GOP structures observed in the evaluated benchmarks keep
I-frame bursts within the maximum temporary deficit. If an I-frame arrives with
insufficient credit, it is retained immediately and the resulting
temporary deficit postpones subsequent P-frame triggers. Thus, normal
native GOP patterns remain compatible with the long-term token-rate
budget.

\subsection{Full Hyperparameter Configuration}
\label{app:hyperparameters}

Tables~\ref{tab:temporal_hparams}--\ref{tab:memory_hparams} report the
default configurations used in all main experiments unless otherwise
specified. Both backbones retain \(N=196\) tokens for an I-frame and
\(n_p=98\) tokens for a sampled P-frame.

\begin{table}[t]
    \centering
    \small
    \setlength{\tabcolsep}{3.5pt}
    \begin{tabular}{lcc}
        \toprule
        Parameter & LLaVA-OV & Qwen3-VL \\
        \midrule
        I-frame token quota \(N\)
            & 196 & 196 \\
        P-frame token quota \(n_p\)
            & 98 & 98 \\
        Target token rate \(r_{\mathrm{tok}}\)
            & 98 token/s & 392 token/s \\
        P-frame credit cost \(p_{\mathrm{cost}}\)
            & 98 & 98 \\
        Burst coefficient \(k_\sigma\)
            & 4.0 & 4.0 \\
        Minimum trigger interval \(\Delta_{\min}\)
            & 0.25 s & 0.25 s \\
        Maximum trigger interval \(\Delta_{\max}\)
            & 8.0 s & 8.0 s \\
        Statistics warm-up \(T_{\mathrm{warm}}\)
            & 2.0 s & 2.0 s \\
        Maximum temporary deficit \(C\)
            & 784 & 784 \\
        Running statistics
            & Cumulative & Cumulative \\
        \bottomrule
    \end{tabular}
    \caption{
        Temporal-sampling and credit-control configurations.
        The target rates correspond to nominal budgets of \(0.5\) fps
        for LLaVA-OneVision and \(2\) fps for Qwen3-VL.
    }
    \label{tab:temporal_hparams}
\end{table}

\begin{table}[t]
    \centering
    \small
    \setlength{\tabcolsep}{3.5pt}
    \begin{tabular}{lc}
        \toprule
        Parameter & Default value \\
        \midrule
        Texture quantile \(q\) & 0.70 (top 30\%)  \\
        Foreground refinement
            & \(3\times3\) dilation + hole filling \\
        Minimum foreground component
            & 4 macroblocks \\
        Minimum motion coverage & 12 macroblocks \\
        Motion-direction coherence & 0.55 \\
        Dynamic pooling coverage & 0.10 \\
        Background representatives \(n_{\mathrm{bg}}\) & 10 \\
        Dynamic-token floor \(n_{\mathrm{dyn}}^{\min}\) & 30 \\
        Static-detail floor \(n_{\mathrm{det}}^{\min}\) & 30 \\
        DPC nearest neighbors \(k_{\mathrm{DPC}}\) & 7 \\
        DPC centroid weight \(\beta\) & 0.80 \\
        DPC tie breaking
            & Deterministic token-index order \\
        Within-type ranking & Attention saliency \\
        \bottomrule
    \end{tabular}
    \caption{
        Default codec-guided token-triage configuration.
        The motion threshold is determined adaptively by the Triangle
        algorithm. Exact ties in DPC are resolved deterministically
        according to token indices.
    }
    \label{tab:triage_hparams}
\end{table}

\begin{table}[t]
    \centering
    \small
    \setlength{\tabcolsep}{3.5pt}
    \begin{tabular}{lc}
        \toprule
        Parameter & Default value \\
        \midrule
        Visual KV budget \(M\) & 6000 \\
        Static similarity threshold \(\tau_s\) & 0.80 \\
        Co-located retention ratio \(\rho\) & 0.30 \\
        Action-sequence similarity \(\tau_f\) & 0.80 \\
        Compression-check cadence \(K_c\)
            & 16 sampled frames \\
        Timestamp markers & Enabled \\
        \bottomrule
    \end{tabular}
    \caption{
        Default type-aware KV-management configuration.
        Compression uses preceding question--answer history when
        available and generic pseudo-queries otherwise.
    }
    \label{tab:memory_hparams}
\end{table}

\subsection{Implementation Environment}
\label{app:environment}

\begin{table*}[t]
    \centering
    \small
    \setlength{\tabcolsep}{5pt}

    \begin{tabular}{p{0.22\textwidth}p{0.72\textwidth}}
        \toprule
        Component & Configuration \\
        \midrule

        Accuracy host
        & Ubuntu 24.04.3 LTS;
          AMD EPYC 7R32 CPU with 48 physical cores and
          96 threads;
          125\,GiB system memory;
          \(4\times\) NVIDIA RTX 3090 GPUs with
          24\,GB memory each.\\

        Efficiency host
        & Ubuntu 22.04.3 LTS with Linux kernel
          \texttt{5.15.0-88-generic};
          \(2\times\) Intel Xeon Silver 4214R CPUs,
          with 24 physical cores and 48 threads in total;
          629\,GiB system memory.
          The node is equipped with
          \(8\times\) NVIDIA A100 80\,GB PCIe GPUs,
          while each efficiency experiment is allocated
          \(1\times\) A100 80\,GB GPU. \\

        Efficiency software environment
        & NVIDIA driver 580.159.03;
          CUDA compatibility version 13.0 as reported by
          \texttt{nvidia-smi};
          system Python 3.10.12;
          Slurm 23.02.3. \\

        Video decoding
        & PyNvVideoCodec 2.1.0;
          FFmpeg 7.0.2-static \\

        LLaVA-OneVision
        & \texttt{lmms-lab/llava-onevision-qwen2-7b-ov};
          FP16;
          Transformers 4.53.3 \\

        Qwen3-VL
        & \texttt{Qwen/Qwen3-VL-8B-Instruct};
          BF16;
          Transformers 4.57.6 \\

        Runtime
        & PyTorch 2.11.0+\texttt{cu130};
          CUDA runtime 13.0;
          cuDNN 9.19.0 \\

        Decoding
        & Greedy decoding with temperature \(0\) and
          repetition penalty \(1.1\) \\

        Batch configuration
        & QA batch size \(1\);
          LLaVA visual batch size \(32\);
          Qwen3-VL encoding chunk size \(8\) \\

        Accuracy repetitions
        & Each reported accuracy result is obtained from one
          complete benchmark evaluation run. \\

        Efficiency repetitions
        & Each efficiency configuration is first executed once
          as a warm-up, and the warm-up result is discarded.
          The measurement is then repeated three times, and the
          median is reported. \\

        Determinism
        & Evaluation uses greedy decoding without stochastic
          sampling. Exact ties in DPC are resolved deterministically
          according to token indices. \\

        \bottomrule
    \end{tabular}

    \caption{
        Hardware, software, model, inference, and measurement
        configurations.
    }
    \label{tab:implementation_environment}
\end{table*}

\paragraph{Hardware consistency for codec priors.}
PyNvVideoCodec relies on the underlying hardware video decoder to
extract codec priors. We observed slight implementation-dependent
differences in the extracted frame-level bit counts and motion vectors
across different GPUs, which may result in small variations in
downstream streaming decisions. Therefore, all accuracy experiments use
codec priors extracted on the same RTX 3090 GPU to ensure consistent
evaluation. Efficiency experiments are conducted separately on an A100
GPU using the same implementation.

\paragraph{Determinism and repeated measurements.}
The evaluation pipeline uses greedy decoding and does not employ
stochastic sampling. Exact ties in DPC are resolved deterministically
according to token indices, and five consecutive GPU executions produce
identical DPC center selections.

Each reported accuracy result is obtained from one complete benchmark
evaluation run. For efficiency evaluation, each configuration is first
executed once as a warm-up, whose result is discarded. The measurement
is then repeated three times, and the median is reported. CUDA
synchronization is applied at the boundaries of all timed regions.

\section{Benchmark Details}
\label{app:benchmark}

All benchmarks use multiple-choice accuracy. Answers are greedily
decoded and evaluated by exact option-letter matching without semantic
judges or partial credit. Online queries are processed chronologically.
For a query at timestamp \(t_q\), the last accessible frame is
\begin{equation}
    g_q
    =
    \min\!\left(
        \left\lfloor t_q f_v \right\rfloor,
        F_v-1
    \right),
    \label{eq:online_cutoff}
\end{equation}
where \(f_v\) and \(F_v\) denote the native frame rate and total frame
count. Offline benchmarks process the complete video sequentially before
answering.

\subsection{StreamingBench}
\label{app:streamingbench}

We evaluate the \emph{Real-Time Visual Understanding} subset, containing
498 videos and 2,495 timestamped questions from ten visual-understanding
tasks. The audio-dependent Omni-Source subset and other interaction
settings outside the visual-only scope of CoTAC are excluded. Frames
after \(t_q\) do not affect sampling, online statistics, token selection,
or memory compression. The reported score is sample-level accuracy over
all 2,495 questions rather than a macro-average over tasks.

\subsection{OVO-Bench}
\label{app:ovobench}

We evaluate \emph{Real-Time Visual Perception} and
\emph{Backward Tracing}, containing 837 and 631 questions, respectively.
The former evaluates evidence around the query time across six subtasks
(OCR, ACR, ATR, STU, FPD, and OJR), while the latter requires retrieving
information observed earlier in the stream across three subtasks
(EPM, ASI, and HLD).

\emph{Forward Active Responding} is excluded because it requires the
model to delay its response until sufficient future evidence arrives,
whereas CoTAC answers each query immediately from the available causal
prefix. Following the official OVO-Bench evaluation protocol,
\(\mathrm{Acc}_{\mathrm{RT}}\) is computed as the unweighted
macro-average over the six Real-Time Visual Perception subtasks, and
\(\mathrm{Acc}_{\mathrm{BW}}\) is computed as the unweighted
macro-average over the three Backward Tracing subtasks. The reported
overall average is
\begin{equation}
    \mathrm{OVO\ Avg.}
    =
    \frac{1}{2}
    \left(
        \mathrm{Acc}_{\mathrm{RT}}
        +
        \mathrm{Acc}_{\mathrm{BW}}
    \right).
    \label{eq:ovo_average}
\end{equation}

\subsection{MVBench}
\label{app:mvbench}

MVBench contains 20 temporal-understanding tasks and 4,000 short-video
questions covering action, motion, ordering, localization, counting,
and multi-step reasoning. CoTAC uses the token-rate configurations in
Table~\ref{tab:temporal_hparams}; therefore, the ``0.5 fps'' and
``2 fps'' entries in the main paper denote matched nominal token budgets,
not fixed uniform sampling rates. Accuracy is computed over all 4,000
questions.

\subsection{EgoSchema}
\label{app:egoschema}

EgoSchema evaluates long-horizon reasoning over approximately
three-minute egocentric videos. We use the publicly labeled 500-question
subset, in which each example contains one video, one question, and five
answer candidates. The reported score is exact-match accuracy over the
500 questions.

\subsection{Video-MME}
\label{app:videomme}

We use the visual-only setting without subtitles, transcriptions, or
audio. Short, Medium, and Long groups each contain 300 videos and 900
questions. The three questions associated with each video share one
sequential full-video encoding. The reported average is
\begin{equation}
    \mathrm{VMME\ Avg.}
    =
    \frac{1}{3}
    \left(
        \mathrm{Acc}_{\mathrm{Short}}
        +
        \mathrm{Acc}_{\mathrm{Medium}}
        +
        \mathrm{Acc}_{\mathrm{Long}}
    \right).
    \label{eq:videomme_average}
\end{equation}
Because the three groups are equally sized, this also equals the
sample-level accuracy over all 2,700 questions.

\section{Additional Efficiency Analysis}
\label{app:efficiency}

\subsection{Real-Time Factor}
\label{app:rtf}

We evaluate whether CoTAC can continuously keep pace with an incoming
video stream using the real-time factor
\begin{equation}
    \mathrm{RTF}
    =
    \frac{T_{\mathrm{proc}}}{T_{\mathrm{video}}},
    \label{eq:appendix_rtf}
\end{equation}
where \(T_{\mathrm{video}}\) is the duration of the processed video
and \(T_{\mathrm{proc}}\) is the corresponding processing time.
An RTF below \(1.0\) indicates that processing is faster than video
arrival.

The processing time includes video decoding, codec-prior extraction,
frame triggering, token triage, ViT encoding, LLM prefill, and KV
compression. It excludes model loading, dataset initialization, and
video download. Since CoTAC uses non-uniform sampling, video duration is
computed directly from timestamps rather than inferred from the nominal
sampling rate.

Measurements are conducted on a single NVIDIA A100 GPU with 80\,GB
memory using LLaVA-OneVision-7B in FP16, a batch size of \(1\), and
greedy decoding. CUDA execution is synchronized at the boundaries of
each timed region using \texttt{torch.cuda.synchronize()}.

We report both the steady-state RTF after the visual KV cache reaches its
6K-token budget and the average RTF over the complete stream. For the
512-second steady-state interval, the measured processing time is
\(219.56\) seconds:
\begin{equation}
    \mathrm{RTF}_{\mathrm{steady}}
    =
    \frac{219.56}{512}
    =
    0.4288
    \approx
    0.429.
    \label{eq:steady_rtf}
\end{equation}

For the complete 1024-second stream, the total processing time is
\(389.82\) seconds:
\begin{equation}
    \mathrm{RTF}_{\mathrm{overall}}
    =
    \frac{389.82}{1024}
    =
    0.3807
    \approx
    0.381.
    \label{eq:overall_rtf}
\end{equation}

\begin{table}[t]
    \centering
    \normalsize
    \renewcommand{\arraystretch}{1.15}
    \begin{tabular*}{\columnwidth}{
        @{\extracolsep{\fill}}
        lccc
        @{}
    }
        \toprule
        Measurement
        & \(T_{\mathrm{video}}\)
        & \(T_{\mathrm{proc}}\)
        & RTF \\
        \midrule
        Steady state
        & 512 s
        & 219.56 s
        & 0.429 \\
        Full stream
        & 1024 s
        & 389.82 s
        & 0.381 \\
        \bottomrule
    \end{tabular*}
    \caption{
        Real-time factor measured on a single NVIDIA A100 GPU.
        Lower is better.
    }
    \label{tab:rtf_results}
\end{table}

The steady-state value is slightly higher because KV compression remains
active after the cache reaches its budget and attention operates over a
longer retained context. Both values remain below \(1.0\), showing that
CoTAC processes the stream faster than new video content arrives.

\section{Additional Ablation Studies}
\label{app:additional_ablation}
\label{app:triage_memory_coupling}

Token triage produces dynamic, static-detail, and background labels for
the downstream type-aware KV operators. The main paper therefore jointly
ablates these two modules, while Table~\ref{tab:triage_memory_ablation}
provides a finer-grained comparison of their coupling.

\begin{table}[t]
    \centering
    \small
    \setlength{\tabcolsep}{4pt}
    \begin{tabular}{p{0.48\columnwidth}ccc}
        \toprule
        Variant
        & Real-Time
        & Backward
        & Avg. \\
        \midrule

        \rowcolor{TableHighlightBlue}
        \textbf{Full CoTAC}
        & \textbf{68.94}
        & \textbf{46.22}
        & \textbf{57.58} \\

        - TA-KV Comp.
        & 59.23
        & 44.50
        & 51.86 \\

        - Triage \& TA-KV Comp.
        & 58.92
        & 45.29
        & 52.10 \\
        \bottomrule
    \end{tabular}
    \caption{
        Finer-grained ablation on OVO-Bench using
        LLaVA-OneVision-7B. Results are reported in percentages.
        ``TA-KV Comp.'' denotes type-aware KV cache compression.
    }
    \label{tab:triage_memory_ablation}
\end{table}

Replacing type-aware KV compression with unified eviction reduces the
average score from \(57.58\%\) to \(51.86\%\). Further removing token
triage yields \(52.10\%\); the two point estimates differ by only
\(0.24\) percentage points. Once type-aware operators are removed, the
predicted labels are no longer consumed downstream, indicating that
token triage primarily serves as the semantic interface for type-aware
memory management rather than an independently effective compression
module.

\section{Full Benchmark Results}
\label{app:full_benchmark_results}

We further report task-level results on StreamingBench and OVO-Bench.
The model groups, frame budgets, and aggregate results follow the main
comparison table. Within each LLaVA-OneVision or Qwen3-VL backbone
group, the best available result in each column is bolded. Task-level
results unavailable from public reports are denoted by ``--''.

\subsection{StreamingBench}
\label{app:full_streamingbench}

Table~\ref{tab:streamingbench_detailed} reports detailed results on the
Real-Time Visual Understanding subset of StreamingBench. The ten tasks
are Object Perception (OP), Causal Reasoning (CR), Clips Summarization
(CS), Attribute Perception (ATP), Event Understanding (EU), Text-Rich
Understanding (TR), Prospective Reasoning (PR), Spatial Understanding
(SU), Action Perception (ACP), and Counting (CT).

\begin{table*}[t]
    \centering

    \begingroup
    \small
    \setlength{\tabcolsep}{1mm}

    \begin{tabularx}{\textwidth}{
        @{}
        >{\raggedright\arraybackslash}p{0.22\textwidth}
        c
        *{11}{Y}
        @{}
    }
        \toprule

        \textbf{Model}
        & \textbf{\#Frames}
        & \textbf{OP}
        & \textbf{CR}
        & \textbf{CS}
        & \textbf{ATP}
        & \textbf{EU}
        & \textbf{TR}
        & \textbf{PR}
        & \textbf{SU}
        & \textbf{ACP}
        & \textbf{CT}
        & \textbf{Avg.} \\

        \midrule

        \firstgrouprow{13}{Proprietary MLLMs}

        Gemini 1.5 Pro
        & 1 fps
        & 79.02
        & 80.47
        & 83.54
        & 79.67
        & 80.00
        & 84.74
        & 77.78
        & 64.23
        & 71.95
        & 48.70
        & 75.69 \\

        GPT-4o
        & 64
        & 77.11
        & 80.47
        & 83.91
        & 76.47
        & 70.19
        & 83.80
        & 66.67
        & 62.19
        & 69.12
        & 49.22
        & 73.28 \\

        \grouprow{13}{Open-source Offline MLLMs}

        InternVL-V2-8B
        & 16
        & 68.12
        & 60.94
        & 69.40
        & 77.12
        & 67.70
        & 62.93
        & 59.26
        & 53.25
        & 54.96
        & 56.48
        & 63.72 \\

        LLaVA-OV2-8B (frame)
        & 256
        & 82.83
        & 82.81
        & 86.75
        & 85.48
        & 79.25
        & 72.59
        & 85.19
        & 66.67
        & 69.97
        & 55.96
        & 76.71 \\

        LLaVA-OV2-8B (codec)
        & 256
        & 74.66
        & 74.22
        & 81.07
        & 78.22
        & 73.58
        & 68.22
        & 72.22
        & 60.57
        & 66.57
        & 55.96
        & 70.90 \\

        \grouprow{13}{Open-source Online MLLMs}

        Flash-VStream-7B
        & --
        & 25.89
        & 43.57
        & 24.91
        & 23.87
        & 27.33
        & 13.08
        & 18.52
        & 25.20
        & 23.87
        & 48.70
        & 23.23 \\

        VideoLLM-online-8B
        & 2 fps
        & 39.07
        & 40.06
        & 34.49
        & 31.05
        & 45.96
        & 32.40
        & 31.48
        & 34.16
        & 42.49
        & 27.89
        & 35.99 \\

        Dispider-7B
        & 1 fps
        & 74.92
        & 75.53
        & 74.10
        & 73.08
        & 74.44
        & 59.92
        & 76.14
        & 62.91
        & 62.16
        & 45.80
        & 67.63 \\

        TimeChat-Online-7B
        & 1 fps
        & 80.22
        & 82.03
        & 79.50
        & 83.33
        & 76.10
        & 78.50
        & 78.70
        & 64.63
        & 69.60
        & 57.98
        & 75.36 \\

        StreamForest-7B
        & 1 fps
        & 83.11
        & 82.81
        & 82.65
        & 84.26
        & 77.50
        & 78.19
        & 76.85
        & 69.11
        & 75.64
        & 54.40
        & 77.26 \\

        \grouprow{13}{Training-free Offline-to-Online Methods}

        LLaVA-OV-7B
        & 64
        & 78.75
        & 78.12
        & 80.76
        & 81.19
        & 71.70
        & 72.59
        & 72.22
        & 63.82
        & 66.01
        & 38.34
        & 71.34 \\

        \quad + ReKV
        & 0.5 fps
        & 76.02
        & 81.25
        & 77.92
        & 76.90
        & 66.04
        & 66.04
        & 69.44
        & 60.98
        & 64.31
        & \textbf{49.22}
        & 69.22 \\

        \quad + HERMES (6K)
        & 0.5 fps
        & 77.93
        & \textbf{82.03}
        & 86.12
        & 81.19
        & 66.04
        & 73.52
        & \textbf{74.07}
        & 63.01
        & 67.71
        & 45.08
        & 72.63 \\

        \quad + CausalMem (6K)
        & 0.5 fps
        & \textbf{80.72}
        & 78.12
        & 83.81
        & 83.23
        & 70.89
        & \textbf{76.80}
        & 73.15
        & 67.76
        & 70.29
        & 36.70
        & 73.75 \\

        \rowcolor{TableHighlightBlue}
        \quad + \textbf{CoTAC (6K)}
        & 0.5 fps
        & 80.00
        & 79.69
        & \textbf{88.33}
        & \textbf{86.00}
        & \textbf{72.96}
        & 72.59
        & 71.30
        & \textbf{68.29}
        & \textbf{70.82}
        & 42.49
        & \textbf{74.62} \\

        \midrule

        Qwen3-VL-8B
        & 2 fps
        & --
        & --
        & --
        & --
        & --
        & --
        & --
        & --
        & --
        & --
        & 78.92 \\

        \quad + HERMES (6K)
        & 2 fps
        & --
        & --
        & --
        & --
        & --
        & --
        & --
        & --
        & --
        & --
        & 81.32 \\

        \rowcolor{TableHighlightBlue}
        \quad + \textbf{CoTAC (6K)}
        & 2 fps
        & 86.38
        & 84.38
        & 90.85
        & 87.79
        & 83.02
        & 85.98
        & 87.96
        & 72.36
        & 77.62
        & 57.51
        & \textbf{81.96} \\

        \bottomrule
    \end{tabularx}

    \endgroup

    \caption{
        Task-level accuracy (\%) on the Real-Time Visual Understanding
        subset of StreamingBench.
        OP, CR, CS, ATP, EU, TR, PR, SU, ACP, and CT denote
        Object Perception, Causal Reasoning, Clips Summarization,
        Attribute Perception, Event Understanding,
        Text-Rich Understanding, Prospective Reasoning,
        Spatial Understanding, Action Perception, and Counting,
        respectively.
        Avg. denotes sample-level accuracy over all questions rather than
        the macro-average of the ten tasks.
        Best available results within each backbone group are bolded;
        ``--'' denotes unavailable task-level results.
    }
    \label{tab:streamingbench_detailed}
\end{table*}

\paragraph{Analysis.}
On the LLaVA-OneVision backbone, CoTAC achieves the highest score on
five of the ten tasks and obtains the best overall accuracy of
\(74.62\%\), outperforming the uncompressed backbone by \(3.28\)
percentage points. The largest gains appear in Clips Summarization
(\(+7.57\)), Attribute Perception (\(+4.81\)), Action Perception
(\(+4.81\)), Spatial Understanding (\(+4.47\)), and Counting
(\(+4.15\)).

The improvements on Clips Summarization, Event Understanding, and
Action Perception are consistent with bit-triggered sampling allocating
more observations to information-dense temporal segments and with
dynamic-memory compression preserving representative action states.
The gains on Attribute Perception and Spatial Understanding further
suggest that motion-guided token triage retains discriminative static
details and spatial evidence while removing repetitive background
tokens. CoTAC does not dominate every category: CausalMem performs best
on Object Perception and Text-Rich Understanding, HERMES leads Causal
and Prospective Reasoning, and ReKV obtains the highest Counting score.
Nevertheless, CoTAC provides the most balanced task-level performance
and the highest overall accuracy.

On Qwen3-VL, CoTAC reaches \(81.96\%\) overall and shows consistently
strong performance across perception, temporal reasoning, and
summarization tasks. Since task-level breakdowns of the corresponding
Qwen3-VL baseline and HERMES are unavailable, quantitative comparisons
within this group are restricted to the reported aggregate scores.

\subsection{OVO-Bench}
\label{app:full_ovobench}

Table~\ref{tab:ovobench_detailed} reports task-level results for
Real-Time Visual Perception and Backward Tracing. Real-Time Visual
Perception contains Optical Character Recognition (OCR), Action
Recognition (ACR), Attribute Recognition (ATR), Spatial Understanding
(STU), Future Prediction (FPD), and Object Recognition (OJR).
Backward Tracing contains Episodic Memory (EPM), Action Sequence
Identification (ASI), and Hallucination Detection (HLD).

\begin{table*}[t]
    \centering

    \begingroup
    \small
    \setlength{\tabcolsep}{1.2pt}
    \renewcommand{\arraystretch}{1.02}

    \begin{tabularx}{\textwidth}{
        @{}
        l
        c
        *{11}{Y}
        c
        @{}
    }
        \toprule

        \multirow{2}{*}{\textbf{Model}}
        & \multirow{2}{*}{\textbf{\#F}}
        & \multicolumn{7}{c}{\textbf{Real-Time Visual Perception}}
        & \multicolumn{4}{c}{\textbf{Backward Tracing}}
        & \multirow{2}{*}{
            \shortstack{\textbf{Overall}\\[-1pt]\textbf{Avg.}}
        } \\

        \cmidrule(lr){3-9}
        \cmidrule(lr){10-13}

        &
        & \textbf{OCR}
        & \textbf{ACR}
        & \textbf{ATR}
        & \textbf{STU}
        & \textbf{FPD}
        & \textbf{OJR}
        & \textbf{Avg.}
        & \textbf{EPM}
        & \textbf{ASI}
        & \textbf{HLD}
        & \textbf{Avg.}
        & \\

        \midrule
        \firstgrouprow{14}{Proprietary MLLMs}

        Gemini 1.5 Pro
        & 1 fps
        & 85.91
        & 66.97
        & 79.31
        & 58.43
        & 63.37
        & 61.96
        & 69.32
        & 58.59
        & 76.35
        & 52.64
        & 62.54
        & 66.41 \\

        GPT-4o
        & 64
        & 69.80
        & 64.22
        & 71.55
        & 51.12
        & 70.30
        & 59.78
        & 64.46
        & 57.91
        & 75.68
        & 48.66
        & 60.75
        & 62.87 \\

        \grouprow{14}{Open-source Offline MLLMs}

        Qwen2-VL-7B
        & 64
        & 69.13
        & 53.21
        & 63.79
        & 50.56
        & 66.34
        & 60.87
        & 60.65
        & 44.44
        & 66.89
        & 34.41
        & 48.58
        & 54.62 \\

        InternVL-V2-8B
        & 16
        & 68.46
        & 58.72
        & 68.97
        & 44.94
        & 67.33
        & 55.98
        & 60.73
        & 43.10
        & 61.49
        & 27.41
        & 44.00
        & 52.37 \\

        LLaVA-OV2-8B (frame)
        & 256
        & 75.84
        & 68.81
        & 75.00
        & 61.80
        & 70.30
        & 64.13
        & 69.31
        & 58.59
        & 67.57
        & 8.06
        & 44.74
        & 57.03 \\

        LLaVA-OV2-8B (codec)
        & 256
        & 55.70
        & 54.13
        & 72.41
        & 56.74
        & 72.00
        & 55.43
        & 61.07
        & 52.19
        & 64.19
        & 5.59
        & 40.65
        & 50.86 \\

        \grouprow{14}{Open-source Online MLLMs}

        Flash-VStream-7B
        & --
        & 25.50
        & 32.11
        & 29.31
        & 33.71
        & 29.70
        & 28.80
        & 29.86
        & 36.36
        & 33.78
        & 5.91
        & 25.35
        & 27.61 \\

        VideoLLM-online-8B
        & 2 fps
        & 8.05
        & 23.85
        & 12.07
        & 14.04
        & 45.54
        & 21.20
        & 20.79
        & 22.22
        & 18.80
        & 12.18
        & 17.73
        & 19.26 \\

        Dispider-7B
        & 1 fps
        & 57.72
        & 49.54
        & 62.07
        & 44.94
        & 61.39
        & 51.63
        & 54.55
        & 48.48
        & 55.41
        & 4.30
        & 36.06
        & 45.31 \\

        TimeChat-Online-7B
        & 1 fps
        & 75.20
        & 46.80
        & 70.70
        & 47.80
        & 69.30
        & 61.40
        & 61.90
        & 55.90
        & 59.50
        & 9.70
        & 41.70
        & 51.80 \\

        StreamForest-7B
        & 1 fps
        & 68.46
        & 53.21
        & 71.55
        & 47.75
        & 65.35
        & 60.87
        & 61.20
        & 58.92
        & 64.86
        & 32.26
        & 52.02
        & 56.61 \\

        \grouprow{14}{Training-free Offline-to-Online Methods}

        LLaVA-OV-7B
        & 64
        & 67.79
        & 55.05
        & 72.41
        & 48.31
        & 72.28
        & 62.50
        & 63.06
        & 57.24
        & 55.41
        & 18.28
        & 43.64
        & 53.35 \\

        \quad + ReKV
        & 0.5 fps
        & 52.35
        & 54.13
        & 69.83
        & 43.26
        & 67.33
        & 57.07
        & 57.33
        & 57.58
        & 56.08
        & 18.82
        & 44.16
        & 50.75 \\

        \quad + HERMES (6K)
        & 0.5 fps
        & 72.48
        & 62.39
        & 69.83
        & 47.75
        & \textbf{73.27}
        & 64.67
        & 65.07
        & \textbf{61.28}
        & 58.78
        & 26.34
        & \textbf{48.80}
        & 56.94 \\

        \quad + CausalMem (6K)
        & 0.5 fps
        & \textbf{75.84}
        & 59.63
        & 73.28
        & 47.19
        & 71.29
        & 63.59
        & 65.14
        & 58.92
        & 58.11
        & \textbf{27.42}
        & 48.15
        & 56.64 \\

        \rowcolor{TableHighlightBlue}
        \quad + \textbf{CoTAC (6K)}
        & 0.5 fps
        & 72.48
        & \textbf{70.64}
        & \textbf{76.72}
        & \textbf{50.56}
        & 69.79
        & \textbf{73.45}
        & \textbf{68.94}
        & 59.73
        & \textbf{59.59}
        & 19.35
        & 46.22
        & \textbf{57.58} \\

        \midrule

        Qwen3-VL-8B
        & 2 fps
        & --
        & --
        & --
        & --
        & --
        & --
        & 68.64
        & --
        & --
        & --
        & 47.03
        & 57.84 \\

        \quad + HERMES (6K)
        & 2 fps
        & --
        & --
        & --
        & --
        & --
        & --
        & 73.21
        & --
        & --
        & --
        & 46.78
        & 60.00 \\

        \rowcolor{TableHighlightBlue}
        \quad + \textbf{CoTAC (6K)}
        & 2 fps
        & 85.23
        & 67.89
        & 81.03
        & 58.99
        & 78.12
        & 76.27
        & \textbf{74.59}
        & 59.93
        & 68.71
        & 21.51
        & \textbf{50.05}
        & \textbf{62.32} \\

        \bottomrule
    \end{tabularx}

    \endgroup

    \caption{
        Task-level accuracy (\%) on OVO-Bench.
        Real-Time Visual Perception contains OCR, ACR, ATR, STU,
        FPD, and OJR, denoting Optical Character Recognition,
        Action Recognition, Attribute Recognition,
        Spatial Understanding, Future Prediction, and
        Object Recognition, respectively.
        Backward Tracing contains EPM, ASI, and HLD, denoting
        Episodic Memory, Action Sequence Identification, and
        Hallucination Detection, respectively.
        The Avg. column under each mode denotes the official unweighted
        macro-average across its subtasks, while Overall Avg. is the
        unweighted mean of the Real-Time and Backward averages
        (for proprietary models, Overall Avg. follows the original
        OVO-Bench report).
        Best available results within each backbone group are bolded;
        ``--'' denotes unavailable task-level results.
    }
    \label{tab:ovobench_detailed}
\end{table*}

\paragraph{Analysis.}
On the LLaVA-OneVision backbone, CoTAC improves the Real-Time average
from \(63.06\%\) to \(68.94\%\). The largest task-level gains over the
backbone occur in Action Recognition (\(+15.59\)), Object Recognition
(\(+10.95\)), Optical Character Recognition (\(+4.69\)), Attribute
Recognition (\(+4.31\)), and Spatial Understanding (\(+2.25\)).
These improvements indicate that codec-guided token triage effectively
preserves moving subjects, discriminative object regions, textual
details, and spatially informative static content. In particular, the
substantial gains on Action and Object Recognition support the use of
motion vectors and texture cues for separating dynamic entities from
redundant background regions.

For Backward Tracing, CoTAC improves Action Sequence Identification by
\(4.18\) percentage points over the backbone. This result is consistent
with the dynamic-memory operator organizing moving entities into
temporal action sequences and preferentially preserving their endpoints
and informative transitions. CoTAC also improves Episodic Memory and
Hallucination Detection over the backbone; however, HERMES achieves the
best Future Prediction (\(73.27\%\)), Episodic Memory (\(61.28\%\)),
and Backward average (\(48.80\%\)), while CausalMem achieves the
highest OCR (\(75.84\%\)) and Hallucination Detection (\(27.42\%\)).
This suggests that CoTAC is particularly effective at retaining
structured action evolution, while explicit episodic retrieval and
hallucination control remain complementary directions.

Overall, CoTAC achieves the best Real-Time average (\(68.94\%\)) and
the highest overall score (\(57.58\%\)) within the LLaVA-OneVision
group. On Qwen3-VL, it further obtains the best available Real-Time
(\(74.59\%\)), Backward (\(50.05\%\)), and overall (\(62.32\%\))
averages, demonstrating that the benefits of codec-guided sampling and
type-aware memory management transfer across backbones. Task-level
comparisons within the Qwen3-VL group are omitted because the
corresponding breakdowns for the baseline and HERMES are unavailable.

\section{Visualization of Codec-Guided Token Triage}
\label{app:qualitative_analysis}

\begin{figure*}[t]
    \centering
    \includegraphics[width=\textwidth]{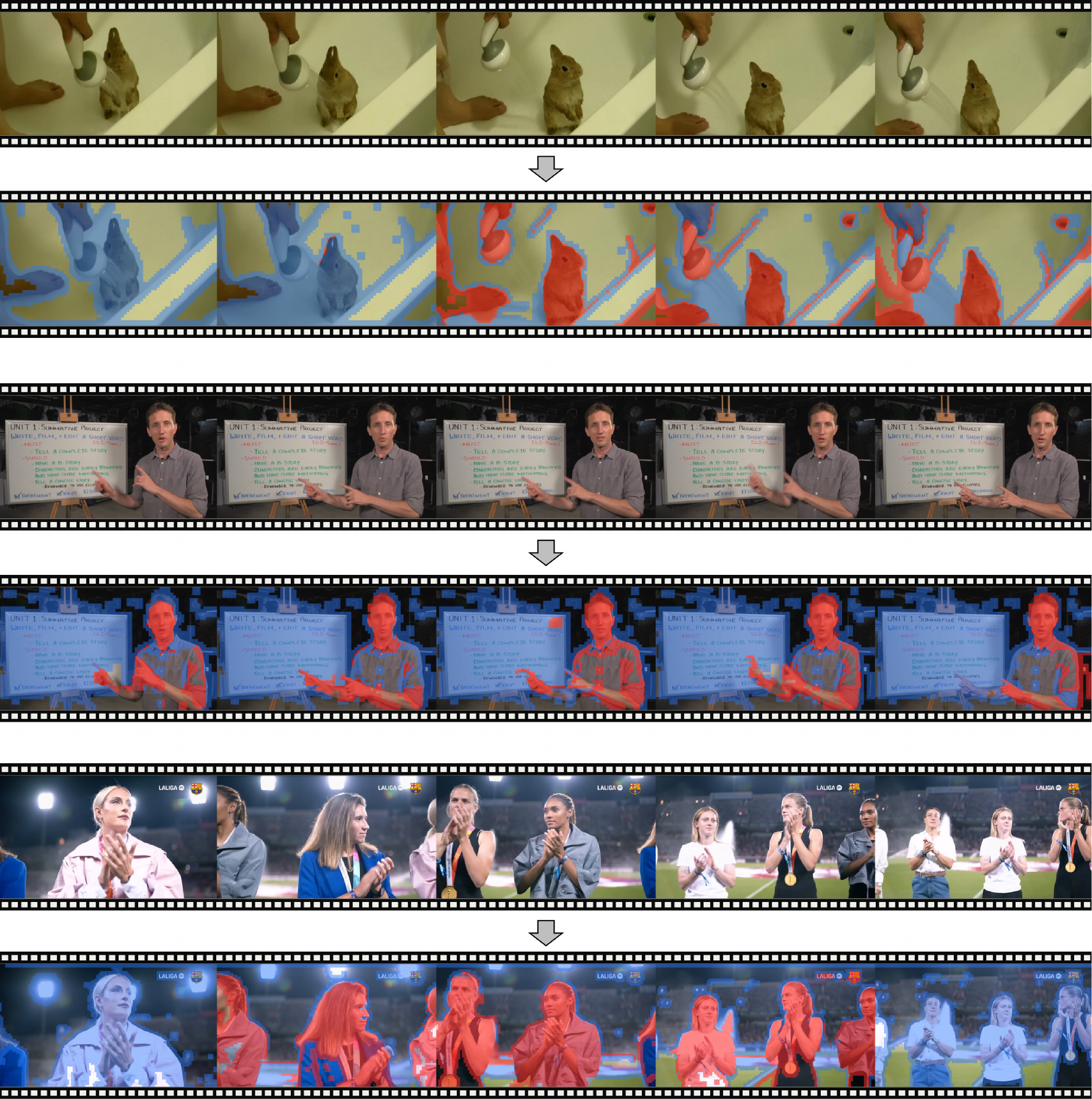}
    \caption{
        Visualization of codec-guided token triage on three videos from
        StreamingBench.
        For each example, the upper row shows the original video frames,
        and the lower row shows the patch-level token types assigned by CoTAC.
        Dynamic patches are highlighted in red, static-detail patches are
        highlighted in blue, and the remaining patches are treated as
        background and omitted from visualization.
        The results show that CoTAC separates moving entities from informative
        static regions while suppressing redundant background patches.
    }
    \label{fig:qualitative_triage_case1}
\end{figure*}

\begin{figure*}[t]
    \centering
    \includegraphics[width=\textwidth]{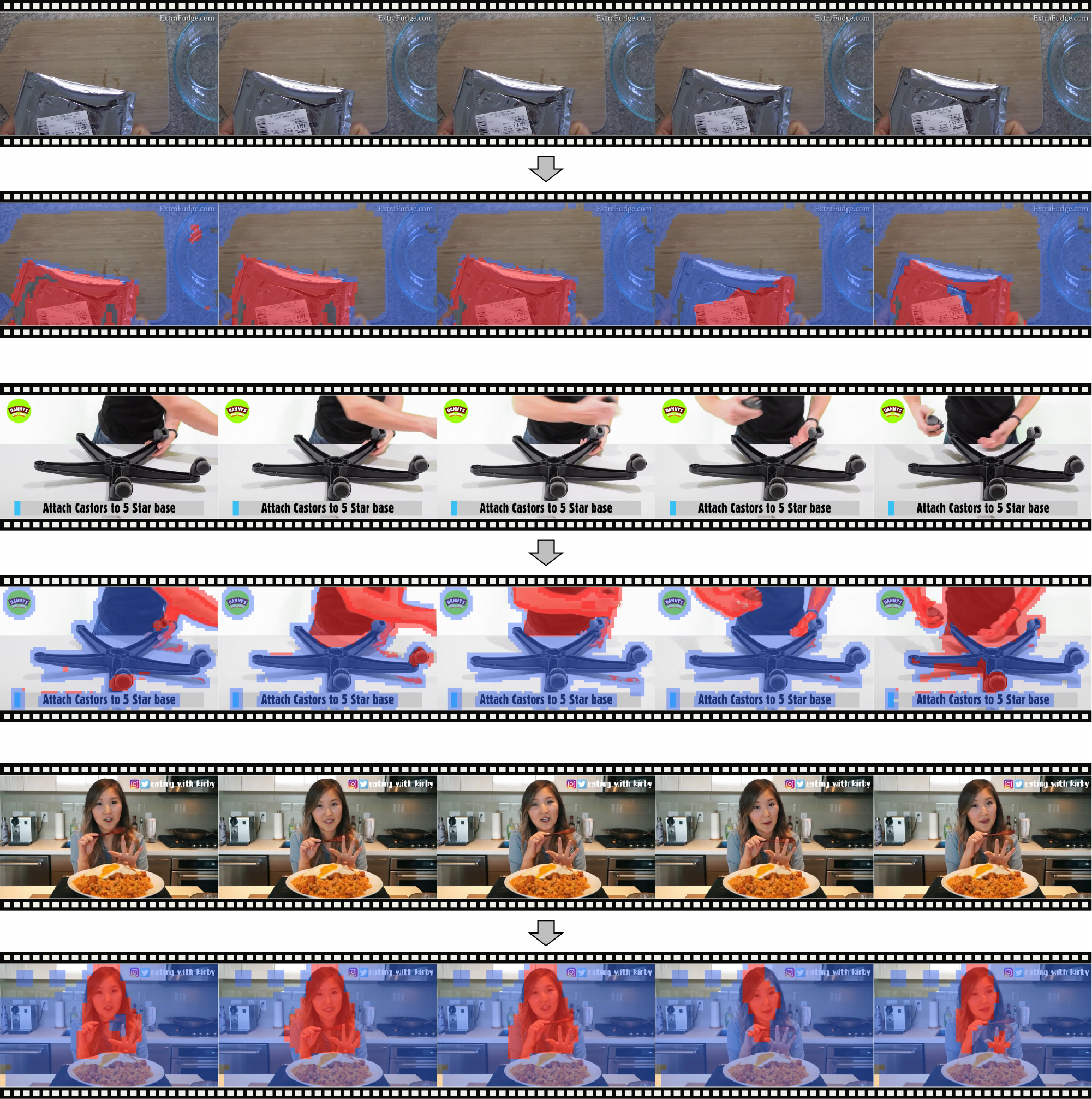}
    \caption{
        Visualization of codec-guided token triage on three videos from
        OVO-Bench.
        For each example, the upper row shows the original video frames,
        and the lower row shows the patch-level token types assigned by CoTAC.
        Dynamic patches are highlighted in red, static-detail patches are
        highlighted in blue, and the remaining patches are treated as
        background and omitted from visualization.
        The results show that CoTAC separates moving entities from informative
        static regions while suppressing redundant background patches.
    }
    \label{fig:qualitative_triage_case2}
\end{figure*}

Figures~\ref{fig:qualitative_triage_case1}
and~\ref{fig:qualitative_triage_case2} present visualizations of the
proposed codec-guided token triage on six videos from StreamingBench and
OVO-Bench. Each visual patch is colored according to its assigned token
type. Dynamic patches are highlighted in red, static-detail patches are
highlighted in blue, and the remaining patches are treated as background
and omitted from visualization. Across diverse scenes, CoTAC
consistently assigns moving objects to dynamic regions while preserving
informative static structures and suppressing redundant background
content. These examples demonstrate that codec priors provide an
interpretable patch-level decomposition before token selection and
subsequently support type-aware KV cache compression.

\section{Limitations}
\label{sec:limitations}

We discuss three limitations of CoTAC.

First, on tasks that require retrieving detailed evidence from far in
the past, CoTAC does not obtain the best result among the compared
training-free methods. On OVO-Bench with LLaVA-OneVision-7B, HERMES
achieves the highest Backward Tracing average of \(48.80\%\), followed
by CausalMem at \(48.15\%\), compared with \(46.22\%\) for CoTAC, and
the gap is largest on Hallucination Detection (\(27.42\%\) for
CausalMem and \(26.34\%\) for HERMES versus \(19.35\%\) for CoTAC;
Table~\ref{tab:ovobench_detailed}). Pose sequence compression preserves
the temporal endpoints and transitions of recurring actions, which
benefits questions about what happened, but it does not explicitly
retain the negative evidence, that is, the absence of an event, that
Hallucination Detection questions typically require. Closing this gap
likely requires a retrieval-style memory component in addition to the
type-aware compression used in this paper.

Second, CoTAC introduces a substantial number of fixed hyperparameters,
about 20 in total, listed in
Tables~\ref{tab:temporal_hparams}--\ref{tab:memory_hparams}, that govern
frame triggering, texture-based foreground gating, motion segmentation,
and KV compression. While these default settings transfer across both
backbones and all five benchmarks in our evaluation without per-dataset
tuning, they are chosen empirically rather than derived from a formal
convergence or optimality analysis, and automatically adapting these
thresholds to diverse video domains remains an open direction.

Third, dynamic memory compression represents each sampled P-frame's
dynamic tokens as a single pose descriptor obtained by mean-pooling all
of that frame's dynamic tokens together, and the detour cost in
Eq.~(8) operates on the resulting one-descriptor-per-frame sequence.
When a frame contains one dominant moving subject, this descriptor is a
reasonable summary of its pose. When a frame contains multiple,
independently moving dynamic subjects, mean-pooling blends their motion
into a single vector, and the resulting detour cost no longer
necessarily reflects the redundancy of any individual subject's
trajectory: two subjects moving in different directions could average
out to a descriptor that appears nearly static from frame to frame.
This choice of frame-level pooling is not an oversight but the outcome
of preliminary experiments. An earlier variant first clustered dynamic
tokens by subject before constructing pose sequences. This produced many
short, single-frame sequences for brief or partially occluded
appearances, fragmenting the dynamic memory and making it difficult to
manage under a bounded budget. Frame-level pooling avoids this
fragmentation at the cost of blending co-occurring subjects, as noted
above. Disentangling co-occurring subjects while keeping action sequences
stable and non-fragmented, for example by tracking per-subject identity
across frames rather than clustering within a single frame, is left to
future work.

\end{document}